\pdfoutput=1
\PassOptionsToPackage{dvipsnames*,svgnames,x11names}{xcolor}
\documentclass[sigconf, screen]{acmart}

\IfFileExists{libertine.sty}{}{\microtypesetup{expansion=false}}

\usepackage{graphicx}
\usepackage{tikz}
\usetikzlibrary{arrows.meta,patterns}
\usepackage{soul}
\usepackage{amsmath}

\usepackage{amssymb}
\usepackage{comment}
\usepackage[normalem]{ulem}
\usepackage[htt]{hyphenat}
\usepackage{braket}
\usepackage[ruled,vlined]{algorithm2e}
\usepackage{listings}
\usepackage{subcaption}
\usepackage{tabularx}
\usepackage{booktabs}
\usepackage{multirow}
\usepackage{makecell}
\usepackage{hyperref}
\usepackage{algpseudocode}

\usepackage{tcolorbox}
\usepackage{colortbl}
\usepackage{grumble}
\usepackage{arydshln}

\usepackage[inline]{enumitem}
\setlist{noitemsep,topsep=0pt,parsep=0pt,partopsep=0pt}

\usepackage[subtle]{savetrees}
\usepackage{setspace}
\usepackage[margin=5pt,font={stretch=0.9}]{caption}

\newcommand{\projecttitle}{QCXL}

\title{CXL Is All You Need for Real-Time Quantum Error Correction}

\author{Emmanouil Giortamis}
\affiliation{%
  \institution{Technical University of Munich}
  \city{Munich}
  \country{Germany}
}
\email{emmanouil.giortamis@tum.de}

\author{Nicolò Carpentieri}
\affiliation{%
  \institution{Technical University of Munich}
  \city{Munich}
  \country{Germany}
}
\email{nicolo.carpentieri@tum.de}

\author{Anubhav Panda}
\affiliation{%
  \institution{Technical University of Munich}
  \city{Munich}
  \country{Germany}
}
\email{anubhav.panda@tum.de}

\author{Harshavardhan Unnibhavi}
\affiliation{%
  \institution{Technical University of Munich}
  \city{Munich}
  \country{Germany}
}
\email{harshavardhan.unnibhavi@tum.de}

\author{Pramod Bhatotia}
\affiliation{%
  \institution{Technical University of Munich}
  \city{Munich}
  \country{Germany}
}
\email{pramod.bhatotia@tum.de}

\definecolor{mycolor}{HTML}{0000FF}

\setcopyright{none}
\renewcommand\footnotetextcopyrightpermission[1]{}

\begin{document}

\begin{abstract}

Quantum error correction turns a quantum computer into a distributed real-time system: every $1.0$--$3.2$\,\textmu s round, hundreds of controllers send syndromes to a set of decoders, and at a feed-forward point the outcome must reach its patch's controllers within the round.
A late outcome stalls dependent gates for whole rounds and costs up to $1.5\times$ as many qubits.
Today's transports offer speed or reach: a raw serial link fits the round between two cards, while PCIe, RDMA, NVQLink, and FPGA RoCE need $2.7$--$8\times$ lower latency.

Compute Express Link (CXL)~3.1 offers both: its loads and stores complete in $170$--$400$\,ns, and its switches route them peer to peer among up to $4{,}096$ devices with no host on the path.
Every piece of the loop's state has one writer at a time and a scheduled read, so posted stores suffice if reads check versions.
We present \projecttitle{}, the first QEC control plane on CXL, built from four mechanisms: versioned line records, a deadline latch for incast, a branch barrier for multicast, and an epoch switch for rebinding.
In simulation, \projecttitle{} is the only transport that closes the loop within a $1.1$\,\textmu s round at scale: $0.91$\,\textmu s at p99.9, $2.1$--$9.0\times$ faster than PCIe, RDMA, and NVQLink, with no added runtime where they add up to $53\%$; it holds this reaction time from $13$ to $410$ controllers and rebinds decoders within a quarter round.

\end{abstract}

\maketitle

\pagestyle{plain}

\section{Introduction}
\label{sec:introduction}

Fault-tolerant quantum computing rests on quantum error correction (QEC), and QEC turns a quantum computer into a distributed, hard real-time control system~\cite{shor_1995, preskill1997faulttolerantquantumcomputation, terhal2015quantum}.
A QEC code encodes each logical qubit in a \emph{patch} of a few hundred physical qubits, whose size and protection grow with the code distance~$d$, and measures parity checks on them every \emph{round}, every $1.0$--$3.2$\,\textmu s on superconducting hardware~\cite{fowloer2012surface, google2025below}.
The qubits are driven and read out by \emph{controllers}, classical instruments that each serve a few dozen qubits~\cite{zhinst2025shfqc, xu2021qubic, qm2023opx1000, qblox2025cluster}, so a patch spans several controllers and a machine of $10$--$30$ logical qubits needs tens to about a hundred (Table~\ref{tab:mot-controllers}).
Every round, all of them send their measurement bits, the \emph{syndrome}, to a handful of decoders, which estimate which errors occurred and must keep pace with the rounds~\cite{barber2025realtime, nvidia2026cudaqqec, pymatching_higgott_2025}.

\begin{figure}[t]
    \centering
    \includegraphics[width=\columnwidth]{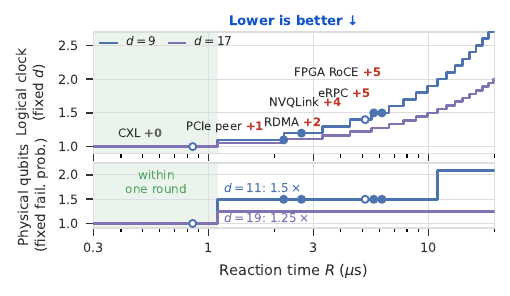}
    \caption{\capsec{Cost of a late loop (\S\ref{sec:req-latency})}{Top: logical clock against a loop within one Willow round~\cite{google2025below}; labels give the rounds missed. Bottom: qubits after raising $d$ to restore the failure probability. CXL and GPU-decoded NVQLink~\cite{caldwell2025nvqlink} are cited, the rest measured.}}
    \label{fig:intro-late}
\end{figure}

Some logical operations also require the decoder to respond within a round.
At such a \emph{feed-forward point}, the outcome of a logical measurement selects the next operation, such as the correction that follows a $T$ gate, and all controllers of the patch must hold that outcome before the operation starts.
If the outcome arrives late, the operation waits, and the patch runs an extra round of error correction for each round of delay.
The program therefore takes longer, and keeping its failure probability over the longer run requires a larger distance, up to $1.5\times$ the physical qubits (Figure~\ref{fig:intro-late}).

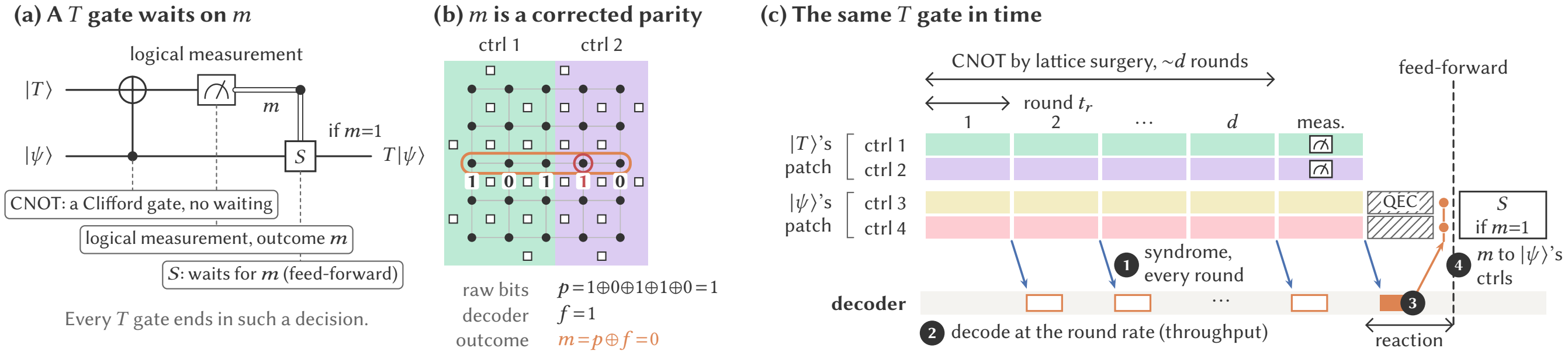
\begin{figure*}[t]
    \centering
    \definecolor{qInk}{HTML}{333333}
\definecolor{qMuted}{HTML}{666666}
\definecolor{qGrid}{HTML}{BBBBBB}
\definecolor{qSyn}{HTML}{4C72B0}
\definecolor{qBit}{HTML}{DD8452}
\definecolor{qErr}{HTML}{C44E52}
\definecolor{qDec}{HTML}{F4F3F0}
\definecolor{qSync}{HTML}{ECECEC}%
\definecolor{qLink}{HTML}{FAFAFA}%
\definecolor{qIdle}{HTML}{E4E4E4}%
\definecolor{qCtrlA}{HTML}{BDEAD5}%
\definecolor{qCtrlB}{HTML}{DCCCF2}%
\definecolor{qCtrlC}{HTML}{F3EDC3}%
\definecolor{qCtrlD}{HTML}{FDCCD2}%
\providecommand{\qmeter}[4]{%
  \draw[qInk, fill=white, line width=0.5pt] ({#1-0.5*#3},{#2-0.5*#4}) rectangle ({#1+0.5*#3},{#2+0.5*#4});
  \draw[qInk, line width=0.45pt] ({#1-0.31*#3},{#2-0.28*#4})
    arc[start angle=180, end angle=0, x radius={0.31*#3}, y radius={0.47*#4}];
  \draw[qInk, line width=0.45pt] ({#1},{#2-0.28*#4}) -- ({#1+0.22*#3},{#2+0.30*#4});}
\providecommand{\qstep}[3]{%
  \node[circle, fill=qInk, text=white, inner sep=0.6pt, minimum size=8pt,
        font=\sffamily\bfseries\fontsize{5.4}{6}\selectfont] at (#1,#2) {#3};}
\begin{tikzpicture}[x=1cm, y=1cm, line cap=round,
    every node/.style={font=\sffamily\fontsize{6.6}{7.6}\selectfont, text=qInk},
    ttl/.style={font=\sffamily\bfseries\fontsize{7.6}{8.6}\selectfont, anchor=base west, inner sep=0pt},
    note/.style={draw=qMuted, line width=0.4pt, rounded corners=1.5pt, fill=white, align=center,
                 inner sep=1.6pt, font=\sffamily\fontsize{6.2}{7.2}\selectfont},
    tau/.style={draw=qInk, line width=0.35pt, rounded corners=1.2pt, fill=white, inner sep=1.3pt},
    small/.style={font=\sffamily\fontsize{5.8}{6.6}\selectfont},
    lead/.style={qMuted, line width=0.4pt, dash pattern=on 1pt off 1.2pt},
    dimn/.style={qInk, line width=0.5pt, {Straight Barb[length=2.2pt]}-{Straight Barb[length=2.2pt]}},
    syn/.style={qSyn, line width=0.7pt, -{Stealth[length=3.2pt]}},
    bit/.style={qBit, line width=0.7pt, -{Stealth[length=3.2pt]}}]

\node[ttl] at (0,4.22) {(a) A $T$ gate waits on $m$};
\def\yT{3.45}\def\yP{2.70}
\draw[qInk, line width=0.6pt] (0.6,\yT) -- (2.09,\yT);
\draw[qInk, line width=0.6pt] (0.6,\yP) -- (4.05,\yP);
\draw[qInk, line width=0.6pt] (1.35,\yP) -- (1.35,\yT);
\fill[qInk] (1.35,\yP) circle (1.6pt);
\draw[qInk, line width=0.6pt, fill=white] (1.35,\yT) circle (0.15);
\draw[qInk, line width=0.6pt] (1.20,\yT) -- (1.50,\yT) (1.35,\yT-0.15) -- (1.35,\yT+0.15);
\qmeter{2.30}{\yT}{0.42}{0.34}
\draw[qInk, line width=0.35pt, double, double distance=1.1pt] (2.51,\yT) -- (3.25,\yT) -- (3.25,\yP+0.17);
\fill[qInk] (3.25,\yT) circle (1.6pt);
\draw[qInk, line width=0.6pt, fill=white] (3.08,\yP-0.17) rectangle (3.42,\yP+0.17);
\node at (3.25,\yP) {$S$};
\node[anchor=east] at (0.57,\yT) {$|T\rangle$};
\node[anchor=east] at (0.57,\yP) {$|\psi\rangle$};
\node[anchor=west] at (4.07,\yP) {$T|\psi\rangle$};
\node[anchor=south] at (2.30,\yT+0.17) {logical measurement};
\node[anchor=north] at (2.92,\yT-0.03) {$m$};
\node[anchor=west] at (3.45,\yP+0.30) {if $m{=}1$};
\draw[lead] (1.35,\yP-0.05) -- (1.35,2.32);
\draw[lead] (2.30,\yT-0.17) -- (2.30,1.92);
\draw[lead] (3.25,\yP-0.17) -- (3.25,1.52);
\node[note, anchor=north] at (1.45,2.32) {CNOT: a Clifford gate, no waiting};
\node[note, anchor=north] at (2.30,1.92) {logical measurement, outcome $m$};
\node[note, anchor=north] at (3.05,1.52) {$S$: waits for $m$ (feed-forward)};
\node[text=qMuted, anchor=north] at (2.30,1.06) {Every $T$ gate ends in such a decision.};

\begin{scope}[xshift=-0.30cm]
\node[ttl] at (5.05,4.22) {(b) $m$ is a corrected parity};
\begin{scope}[shift={(5.49,1.78)}, x=0.42cm, y=0.42cm]
  \fill[qCtrlA] (-0.75,-0.75) rectangle (2.25,4.75);
  \fill[qCtrlB] (2.25,-0.75) rectangle (4.75,4.75);
  \node[anchor=south] at (0.75,4.75) {ctrl 1};
  \node[anchor=south] at (3.50,4.75) {ctrl 2};
  \foreach \i/\j in {0/0,0/1,0/2,0/3,1/0,1/1,1/2,1/3,2/0,2/1,2/2,2/3,3/0,3/1,3/2,3/3}
    \draw[qGrid, line width=0.3pt] (\i,\j) rectangle ++(1,1);
  \foreach \x/\y in {-0.5/0.5,-0.5/2.5,0.5/0.5,0.5/1.5,0.5/2.5,0.5/3.5,0.5/4.5,1.5/-0.5,1.5/0.5,1.5/1.5,
                     1.5/2.5,1.5/3.5,2.5/0.5,2.5/1.5,2.5/2.5,2.5/3.5,2.5/4.5,3.5/-0.5,3.5/0.5,3.5/1.5,
                     3.5/2.5,3.5/3.5,4.5/1.5,4.5/3.5}
    \draw[qInk, fill=white, line width=0.4pt] (\x-0.11,\y-0.11) rectangle (\x+0.11,\y+0.11);
  \foreach \i in {0,...,4} \foreach \j in {0,...,4} \fill[qInk] (\i,\j) circle (1.4pt);
  \draw[qBit, line width=0.9pt, rounded corners=3pt] (-0.27,1.73) rectangle (4.27,2.27);
  \draw[qErr, line width=0.8pt] (3,2) circle (0.24);
  \foreach \i/\b/\col in {0/1/qInk,1/0/qInk,2/1/qInk,3/1/qErr,4/0/qInk}
    \node[fill=white, inner sep=0.7pt, rounded corners=0.8pt, font=\sffamily\bfseries\fontsize{6.2}{7}\selectfont,
          text=\col] at (\i,1.52) {\b};
\end{scope}
\node[anchor=east, text=qMuted] at (6.25,1.20) {raw bits};
\node[anchor=west] at (6.35,1.20) {$p = 1{\oplus}0{\oplus}1{\oplus}1{\oplus}0 = 1$};
\node[anchor=east, text=qMuted] at (6.25,0.91) {decoder};
\node[anchor=west] at (6.35,0.91) {$f = 1$};
\node[anchor=east, text=qMuted] at (6.25,0.62) {outcome};
\node[anchor=west, text=qBit] at (6.35,0.62) {$m = p \oplus f = 0$};
\end{scope}

\node[ttl] at (8.45,4.22) {(c) The same $T$ gate in time};
\begin{scope}[shift={(8.45,0.55)}]
\def\cw{1.00}\def\cz{1.85}\def\lh{0.25}
\def\yA{2.16}\def\yB{1.88}\def\yC{1.50}\def\yD{1.22}
\def\tick{7.85}\def\xb{7.74}\def\xe{8.90}
\def\dlo{0.36}\def\dhi{0.62}
\foreach \c/\lab in {0/1,1/2,2/{$\cdots$},3/$d$,4/meas.} {
  \foreach \y/\col in {\yA/qCtrlA,\yB/qCtrlB,\yC/qCtrlC,\yD/qCtrlD}
    \fill[\col] ({\cz+\c*\cw+0.025},\y) rectangle ({\cz+(\c+1)*\cw-0.025},\y+\lh);
  \node[anchor=south, inner sep=1.5pt] at ({\cz+(\c+0.5)*\cw},\yA+\lh) {\lab};
}
\qmeter{\cz+4.5*\cw}{\yA+0.125}{0.25}{0.19}
\qmeter{\cz+4.5*\cw}{\yB+0.125}{0.25}{0.19}
\foreach \y in {\yC,\yD}
  \draw[qMuted, line width=0.4pt, pattern=north east lines, pattern color=qMuted]
    ({\cz+5*\cw+0.03},\y) rectangle ({\xb-0.12},\y+\lh);
\node[fill=white, inner sep=0.5pt, small] at ({(\cz+5*\cw+\xb-0.09)/2},\yC+0.125) {QEC};
\foreach \y/\n in {\yA/1,\yB/2,\yC/3,\yD/4}
  \node[anchor=east] at ({\cz-0.08},\y+0.125) {ctrl \n};
\draw[qMuted, line width=0.4pt] (1.06,\yB+0.01) -- (0.99,\yB+0.01) -- (0.99,\yA+\lh-0.01) -- (1.06,\yA+\lh-0.01);
\draw[qMuted, line width=0.4pt] (1.06,\yD+0.01) -- (0.99,\yD+0.01) -- (0.99,\yC+\lh-0.01) -- (1.06,\yC+\lh-0.01);
\node[anchor=east, align=right] at (0.93,{(\yB+\yA+\lh)/2}) {$|T\rangle$'s\\ patch};
\node[anchor=east, align=right] at (0.93,{(\yD+\yC+\lh)/2}) {$|\psi\rangle$'s\\ patch};
\fill[qDec] (\cz-0.03,\dlo) rectangle (\xe,\dhi);
\node[anchor=east, font=\sffamily\bfseries\fontsize{6.6}{7.6}\selectfont] at ({\cz-0.08},{(\dlo+\dhi)/2}) {decoder};
\foreach \c in {0,1,3,4} {
  \draw[syn] ({\cz+(\c+1)*\cw},\yD-0.03) -- ({\cz+(\c+1)*\cw+0.17},\dhi+0.03);
  \ifnum\c=4
    \fill[qBit] ({\cz+(\c+1)*\cw+0.17},\dlo+0.04) rectangle ++(0.40,0.18);
  \else
    \draw[qBit, line width=0.6pt, fill=white] ({\cz+(\c+1)*\cw+0.17},\dlo+0.04) rectangle ++(0.40,0.18);
  \fi
}
\node at ({\cz+3*\cw+0.37},{(\dlo+\dhi)/2}) {$\cdots$};
\draw[bit] ({\cz+5*\cw+0.57},\dhi-0.04) -- (\xb,\yD-0.03);
\draw[qBit, line width=0.7pt] (\xb,\yD-0.03) -- (\xb,\yC+0.125);
\foreach \y in {\yC,\yD} \draw[qBit, fill=qBit, line width=0.3pt, draw=white] (\xb,\y+0.125) circle (1.7pt);
\draw[qInk, line width=0.6pt, dash pattern=on 2.2pt off 1.6pt] (\tick,0.25) -- (\tick,3.02);
\node[anchor=south, inner sep=1.5pt] at (\tick,3.02) {feed-forward};
\draw[qInk, line width=0.55pt, fill=white] (\tick+0.07,\yD) rectangle (\xe,\yC+\lh);
\node[align=center] at ({(\tick+\xe)/2+0.03},{(\yD+\yC+\lh)/2}) {$S$\\ if $m{=}1$};
\draw[dimn] (\cz+0.02,2.75) -- ({\cz+\cw-0.02},2.75);
\node[anchor=west] at ({\cz+\cw+0.02},2.75) {round $t_r$};
\draw[dimn] (\cz+0.02,3.02) -- ({\cz+4*\cw-0.02},3.02);
\node[anchor=south, inner sep=1.5pt] at ({\cz+2*\cw},3.04) {CNOT by lattice surgery, ${\sim}d$ rounds};
\draw[dimn] ({\cz+5*\cw},0.24) -- (\tick,0.24);
\node[anchor=north, inner sep=1.5pt] at ({(\cz+5*\cw+\tick)/2},0.21) {reaction};
\qstep{\cz+2*\cw+0.30}{0.92}{1}
\node[anchor=west, align=left] at ({\cz+2*\cw+0.39},0.92) {syndrome,\\ every round};
\qstep{\cz+0.10}{0.15}{2}
\node[anchor=west] at ({\cz+0.20},0.15) {decode at the round rate (throughput)};
\qstep{\cz+5*\cw+0.54}{\dlo+0.13}{3}
\qstep{\xb+0.17}{0.92}{4}
\node[anchor=west, align=left] at (\xb+0.26,0.92) {$m$ to $|\psi\rangle$'s\\ ctrls};

\end{scope}
\end{tikzpicture}
    \caption{\capsec{QEC background (\S\ref{sec:bg-qec})}{\textbf{(a)}~A $T$ gate consumes a magic state $|T\rangle$ and applies $S$ only if the logical measurement returns $m{=}1$. \textbf{(b)}~$m$ is the parity of the patch's raw bits along a logical operator, corrected by the decoder. \textbf{(c)}~Syndromes stream to the decoder every round, and after the measurement the decoder returns $m$ to $|\psi\rangle$'s controllers.}}
    \label{fig:bg-loop}
\end{figure*}

Fast decoders have moved this deadline onto the link between the controllers and the decoders~\cite{tang2026hierarchical}.
On our V80 FPGA, the state-of-the-art decoder Helios~\cite{liyanage2023helios} decodes a $d{=}9$ round in $184$\,ns at the median and $308$\,ns at p99, which leaves about $0.65$\,\textmu s of the $1.1$\,\textmu s round of Google's Willow processor~\cite{google2025below}, our reference throughout, for the syndromes to fan in and the outcome to fan out, once readout and the patch's agreement on the outcome are charged.
The link therefore has to meet four requirements, which we derive in \S\ref{sec:requirements}.

\emph{Tail-bounded latency (R1):} the syndromes and the outcome must fit in this budget at the tail of the link's latency distribution, since a feed-forward point waits for its slowest copy.
\emph{Decision delivery (R2):} all controllers of the patch must apply the same, current outcome, the \emph{decision}, in the same round.
A controller that applies an outdated outcome runs an operation the program never contained, and no later syndrome reveals the error, so each controller must tell the current outcome from the previous one, and a late copy must make the whole patch wait together.
\emph{Synchronized incast (R3):} all controllers send their syndromes at the same moment every round, and each decoder needs its last fragment on time.
\emph{Scheduled multicast (R4):} each outcome goes to the controllers that share it, a set the compiled program fixes in advance and redraws every few rounds.

We judge transports on two properties: \emph{reaction time}, the delay from the last measurement to the outcome at the controllers (R1), and \emph{reach}, the number of controllers and decoders they connect peer to peer (R3, R4); today's transports offer one of the two.
We compare them by the round trip of a $64$-byte message, the shape of the loop, against R1's ${\sim}0.65$\,\textmu s budget (Table~\ref{tab:req-transports}).
Only a raw serial link fits the budget, at $0.40$\,\textmu s, and it connects exactly two cards, while the machine needs tens to about a hundred controllers, up to $50\times$ more endpoints.
The transports that reach further need $2.7$--$8\times$ lower latency to fit: a PCIe read of a peer FPGA takes $1.75$\,\textmu s ($2.7\times$) and reaches only the devices under one host's root complex, RDMA on a commodity NIC $2.2$\,\textmu s ($3.4\times$), NVQLink, the link built specifically for this loop~\cite{nvidia2025nvqlink, caldwell2025nvqlink}, $2.9$\,\textmu s ($4.5\times$) after a GPU decode that alone fills nearly two rounds at $2.1$\,\textmu s~\cite{nvidia2026cudaqrealtime}, and a RoCE stack inside the FPGA $5.2$\,\textmu s ($8\times$).
The outcome then misses the feed-forward point, and the operation that waits on it loses whole rounds: one over PCIe, two over RDMA, four over NVQLink, and five over the FPGA's RoCE stack.
Figure~\ref{fig:intro-late} shows their cost: they slow the logical clock by up to $1.5\times$, and restoring the program's failure probability at $d{=}9$ takes $1.5\times$ the physical qubits.
This gap leads us to the following research question:

\researchquestion{How can the classical control plane of a fault-tolerant quantum computer deliver every syndrome and decision within one round, with QEC's semantics, across hundreds of controllers?}

Compute Express Link (CXL)~3.1 offers both the required reaction time and reach~\cite{cxl31_spec, dassharma2024cxl}.
A CXL load or store completes in $170$--$400$\,ns under production load and a fabric hop costs tens of nanoseconds~\cite{gholkar2026vistara, panmnesia2026cxlswitch}, and port-based routing (PBR) connects up to $4{,}096$ endpoints peer to peer in non-tree topologies, with no host root complex on the path~\cite{an2026xerxes, panmnesia2026cxlswitch}.
It is an open standard in shipping silicon: CXL ASICs run across millions of servers with tails comparable to local DRAM~\cite{gholkar2026vistara}, and PBR switches are sampling~\cite{panmnesia2026cxlswitch}.
This work is the first to design the classical control plane of a fault-tolerant quantum computer on a CXL~3.1 fabric.

CXL's routed stores supply the transport, and the loop needs three properties on top of them.
\circled{1}~\emph{Single-writer entries.} Each outcome entry has one writer, the decoder, and one reader, its controller. A store addressed to that controller, atomic per $64$-byte line and naming the measurement it settles, is all the entry needs; CXL's coherence would add a coherency agent and two traversals to the real-time path, tripling the fabric crossings within R1's budget (R2).
\circled{2}~\emph{Deadlines.} A store arrives whenever the fabric delivers it. The decoder must start each round on time even when one controller's syndrome is late, and when one copy of an outcome is late, the whole patch must detect it and wait a round together (R1--R3).
\circled{3}~\emph{Fast rebinding.} Logical gates reassign decoders every few microseconds, while CXL's fabric manager, which configures the switches, rebinds by hot-plug in at least $100$\,ms~\cite{pcie6_spec}, so fast rebinding belongs in the data plane (R3, R4).

The key insight is that \emph{every piece of the loop's state has a fixed writer and a fixed time at which it is read}.
Between two rebindings, an interval we call an \emph{epoch}, each line of memory has exactly one writer, and all reads happen at a time the compiled schedule fixes in advance.
Posted peer-to-peer stores can therefore carry the whole loop, and correctness reduces to checking, at each scheduled read, that the expected version has landed.

We present \projecttitle{}, a control plane on PBR switches that builds on this insight with four mechanisms (\S\ref{sec:design}).
It answers \circled{1} with \emph{line records} that carry their own version and measurement tag in the same line.
It answers \circled{2} with a \emph{deadline latch} that closes each incast on time and a \emph{branch barrier} that makes a patch branch as one.
It answers \circled{3} with an \emph{epoch switch} that starts a new epoch at a scheduled round, by switching all endpoints to a pre-loaded table on a record sent through the fabric itself.
With these mechanisms, a late outcome costs its patch one round of error correction, which all its controllers take together.
Decision traffic stays small and is set by the program: at most $3$--$10$ line writes per round, whatever the qubits' error rate (\S\ref{sec:req-fanout}).

We implement \projecttitle{} in a discrete-event model of a CXL~3.1 fabric, calibrated on our testbed, and compare it against PCIe peer-to-peer DMA, RDMA, and NVQLink at a $1.1$\,\textmu s round (\S\ref{sec:evaluation}).
\projecttitle{} delivers decisions at $0.91$\,\textmu s at p99.9, within the round and $2.1$--$9.0\times$ faster than the baselines, whose reaction time exceeds the round at every feed-forward point.
It adds no runtime to a program, while the baselines lengthen programs by $9$--$53\%$ and need $50\%$ more physical qubits.
Its reaction time stays at $0.85$--$0.92$\,\textmu s from $13$ to $410$ controllers, and an epoch switch rebinds a decoder within a quarter round.

\smallskip
\noindent
In summary, we make the following contributions:
\begin{itemize}
    \item \textbf{Requirements and measurements:} We derive four requirements for real-time QEC from stabilizer circuits and published vendor primitives, and measure six transports against them on an FPGA testbed (\S\ref{sec:requirements}, \S\ref{sec:motivation}).
    \item \textbf{Delivery semantics on CXL:} We design \projecttitle{}, which builds the delivery semantics QEC needs on CXL~3.1 stores, as addressed, line-atomic, versioned writes checked on schedule, and keeps CXL's coherence off the real-time path (\S\ref{sec:design}).
    \item \textbf{Sub-round control at scale:} In a gem5 model of a CXL~3.1 fabric, which we release, we show that \projecttitle{} keeps the loop within a $1.1$\,\textmu s round at p99.9 from $13$ to $410$ controllers, with one switch between each controller and its decoder, $2.1$--$9.0\times$ faster than PCIe, RDMA, and NVQLink, and rebinds decoders within a quarter round (\S\ref{sec:evaluation}).
    \item \textbf{Lessons for any control plane:} We distill lessons that hold for any fabric, among them that a $2.1$\,\textmu s GPU decode exceeds the round over a zero-latency link, and datacenter transports exceed it at $2.2$--$5.7$\,\textmu s with an ideal decoder (\S\ref{sec:lessons}).
\end{itemize}

\begin{figure*}[t]
    \centering
    \definecolor{qInk}{HTML}{333333}
\definecolor{qMuted}{HTML}{666666}
\definecolor{qGrid}{HTML}{BBBBBB}
\definecolor{qSyn}{HTML}{4C72B0}
\definecolor{qBit}{HTML}{DD8452}
\definecolor{qErr}{HTML}{C44E52}
\definecolor{qDec}{HTML}{F4F3F0}
\definecolor{qSync}{HTML}{ECECEC}%
\definecolor{qLink}{HTML}{FAFAFA}%
\definecolor{qIdle}{HTML}{E4E4E4}%
\definecolor{qCtrlA}{HTML}{BDEAD5}%
\definecolor{qCtrlB}{HTML}{DCCCF2}%
\definecolor{qCtrlC}{HTML}{F3EDC3}%
\definecolor{qCtrlD}{HTML}{FDCCD2}%
\providecommand{\qmeter}[4]{%
  \draw[qInk, fill=white, line width=0.5pt] ({#1-0.5*#3},{#2-0.5*#4}) rectangle ({#1+0.5*#3},{#2+0.5*#4});
  \draw[qInk, line width=0.45pt] ({#1-0.31*#3},{#2-0.28*#4})
    arc[start angle=180, end angle=0, x radius={0.31*#3}, y radius={0.47*#4}];
  \draw[qInk, line width=0.45pt] ({#1},{#2-0.28*#4}) -- ({#1+0.22*#3},{#2+0.30*#4});}
\providecommand{\qstep}[3]{%
  \node[circle, fill=qInk, text=white, inner sep=0.6pt, minimum size=8pt,
        font=\sffamily\bfseries\fontsize{5.4}{6}\selectfont] at (#1,#2) {#3};}
\begin{tikzpicture}[x=1cm, y=1cm, line cap=round,
    every node/.style={font=\sffamily\fontsize{6.6}{7.6}\selectfont, text=qInk},
    ttl/.style={font=\sffamily\bfseries\fontsize{7.6}{8.6}\selectfont, anchor=base west, inner sep=0pt},
    note/.style={draw=qMuted, line width=0.4pt, rounded corners=1.5pt, fill=white, align=center,
                 inner sep=1.6pt, font=\sffamily\fontsize{6.2}{7.2}\selectfont},
    tau/.style={draw=qInk, line width=0.35pt, rounded corners=1.2pt, fill=white, inner sep=1.3pt},
    small/.style={font=\sffamily\fontsize{5.8}{6.6}\selectfont},
    lead/.style={qMuted, line width=0.4pt, dash pattern=on 1pt off 1.2pt},
    dimn/.style={qInk, line width=0.5pt, {Straight Barb[length=2.2pt]}-{Straight Barb[length=2.2pt]}},
    syn/.style={qSyn, line width=0.7pt, -{Stealth[length=3.2pt]}},
    bit/.style={qBit, line width=0.7pt, -{Stealth[length=3.2pt]}}]

\begin{scope}[xshift=-8.45cm]
\node[ttl] at (8.45,4.22) {(a) The QEC loop is a distributed system};
\draw[qInk, line width=0.5pt, rounded corners=2pt, fill=white] (8.55,0.80) rectangle (9.75,3.75);
\node[anchor=south, inner sep=1.5pt] at (9.15,3.75) {QPU};
\fill[qCtrlA] (8.70,3.25) rectangle (9.60,3.65);  \fill[qCtrlB] (8.70,2.85) rectangle (9.60,3.25);
\fill[qCtrlC] (8.70,2.30) rectangle (9.60,2.70);  \fill[qCtrlD] (8.70,1.90) rectangle (9.60,2.30);
\fill[qIdle]  (8.70,0.92) rectangle (9.60,1.72);
\foreach \py in {2.85,1.90,0.92} \foreach \i in {0,...,3} \foreach \j in {0,...,3}
  \fill[qInk] ({8.81+0.227*\i},{\py+0.10+0.20*\j}) circle (0.55pt);
\node[fill=white, inner sep=0.7pt, rounded corners=0.8pt] at (9.15,3.25) {$|T\rangle$};
\node[fill=white, inner sep=0.7pt, rounded corners=0.8pt] at (9.15,2.30) {$|\psi\rangle$};
\foreach \y in {3.45,3.05,2.50,2.10,1.12}
  \draw[qMuted, line width=0.45pt] (9.60,\y) -- (10.15,\y);
\fill[qSync, rounded corners=2pt] (10.05,0.42) rectangle (11.55,3.75);
\node[anchor=south, inner sep=1.5pt] at (10.80,3.75) {$N$ controllers};
\foreach \y/\col/\lab in {3.45/qCtrlA/1, 3.05/qCtrlB/2, 2.50/qCtrlC/3, 2.10/qCtrlD/4, 1.12/white/N} {
  \draw[qInk, line width=0.4pt, fill=\col] (10.15,\y-0.16) rectangle (11.45,\y+0.16);
  \node[anchor=west] at (10.18,\y) {ctrl $\lab$};
}
\node at (10.45,1.62) {$\vdots$};
\node[tau] at (11.05,1.62) {$\tau_{\mathrm{ctrl}}$};
\node[small, text=qMuted, align=center] at (10.80,0.65) {clock and\\ trigger sync};
\foreach \y in {2.50,2.10} {
  \draw[qBit, line width=0.5pt, fill=white] (11.12,\y-0.11) rectangle (11.38,\y+0.11);
  \node[text=qBit, small] at (11.25,\y) {$m$};
}
\draw[qGrid, line width=0.4pt, rounded corners=2pt, fill=qLink] (11.80,0.80) rectangle (14.55,3.75);
\node[anchor=south, inner sep=1.5pt] at (13.175,3.75) {classical link};
\foreach \y in {3.45,3.05,2.50,2.10,1.12}
  \draw[qSyn, line width=0.6pt] (11.45,\y+0.05) to[out=0, in=180] (14.15,3.25);
\draw[qSyn, line width=1.1pt, -{Stealth[length=4pt]}] (14.15,3.25) -- (14.86,3.25);
\foreach \y in {2.50,2.10}
  \draw[white, line width=2.4pt] (14.15,2.65) to[out=180, in=0] (11.50,\y-0.05);
\foreach \y in {2.50,2.10}
  \draw[bit] (14.15,2.65) to[out=180, in=0] (11.47,\y-0.05);
\draw[qBit, line width=1.1pt] (14.86,2.65) -- (14.15,2.65);
\node[tau, anchor=south] at (14.22,3.33) {$\tau_{\mathrm{link}}$};
\node[tau, anchor=north] at (14.22,2.57) {$\tau_{\mathrm{link}}$};
\node[text=qSyn, anchor=east] at (14.45,1.40) {incast: syndromes};
\node[text=qBit, anchor=east, align=right] at (14.45,1.02) {multicast: $m$\\ to $|\psi\rangle$'s ctrl 3, 4};
\node[anchor=south, inner sep=1.5pt] at (15.69,3.75) {$M$ decoders};
\draw[qInk, line width=0.5pt, fill=qDec] (14.88,2.35) rectangle (16.50,3.60);
\node[font=\sffamily\bfseries\fontsize{6.6}{7.6}\selectfont] at (15.69,3.30) {decoder 1};
\node[text=qMuted] at (15.69,3.00) {FPGA / GPU};
\node[tau] at (15.69,2.64) {$\tau_{\mathrm{dec}}$};
\draw[qGrid, line width=0.5pt, dash pattern=on 2pt off 1.5pt] (14.88,1.70) rectangle (16.50,2.10);
\node[text=qMuted] at (15.69,1.90) {decoder 2};
\node[text=qMuted] at (15.69,1.55) {$\vdots$};
\draw[qGrid, line width=0.5pt, dash pattern=on 2pt off 1.5pt] (14.88,0.85) rectangle (16.50,1.25);
\node[text=qMuted] at (15.69,1.05) {decoder $M$};
\node[small, text=qMuted, anchor=west, align=left] at (16.56,1.48) {other\\ windows};
\end{scope}

\node[ttl] at (9.90,4.22) {(b) What the reaction time is comprised of};
\begin{scope}[shift={(-0.40,0.45)}]
\def\xm{11.35}\def\xo{11.85}\def\xi{12.46}\def\xii{13.87}\def\xiii{15.21}\def\xiv{16.62}\def\xr{17.70}%
\def\cl{1.90}\def\ch{2.36}\def\el{0.75}\def\eh{1.05}
\fill[qSync] (\xm-0.03,\cl) rectangle (\xr,\ch);
\fill[qDec] (\xm-0.03,\el) rectangle (\xr,\eh);
\node[anchor=east] at (\xm-0.08,{(\cl+\ch)/2}) {ctrls};
\node[anchor=east, text=qMuted] at (\xm-0.08,{(\eh+\cl)/2}) {link};
\node[anchor=east, font=\sffamily\bfseries\fontsize{6.6}{7.6}\selectfont] at (\xm-0.08,{(\el+\eh)/2}) {decoder};
\fill[qCtrlA] (\xm,{(\cl+\ch)/2}) rectangle (\xo-0.025,\ch);
\fill[qCtrlB] (\xm,\cl) rectangle (\xo-0.025,{(\cl+\ch)/2});
\qmeter{(\xm+\xo)/2}{(\cl+\ch)/2}{0.25}{0.19}
\draw[qInk, line width=0.45pt, fill=white] (\xo+0.025,\cl+0.03) rectangle (\xi-0.025,\ch-0.03);
\draw[syn] (\xi,\cl-0.02) -- (\xii,\eh+0.02);
\fill[qBit] (\xii+0.025,\el+0.02) rectangle (\xiii-0.025,\eh-0.02);
\node[small, text=white] at ({(\xii+\xiii)/2},{(\el+\eh)/2}) {decode $\to m$};
\draw[bit] (\xiii,\eh+0.02) -- (\xiv,\cl-0.02);
\draw[qInk, line width=0.6pt, dash pattern=on 2.2pt off 1.6pt] (\xiv,0.55) -- (\xiv,3.02);
\node[anchor=south, inner sep=1.5pt] at (\xiv,3.02) {feed-forward};
\draw[qInk, line width=0.55pt, fill=white] (\xiv+0.07,\cl-0.06) rectangle (\xr,\ch+0.06);
\node[align=center] at ({(\xiv+\xr)/2+0.03},{(\cl+\ch)/2}) {$S$\\ if $m{=}1$};
\draw[dimn] (\xo,2.62) -- (\xiv,2.62);
\node[anchor=south east, inner sep=1.5pt] at (\xiv-0.08,2.64)
  {reaction $= \tau_{\mathrm{ctrl}} + 2\,\tau_{\mathrm{link}} + \tau_{\mathrm{dec}} \le t_r = 1.1\,\mu$s};
\foreach \a/\b/\t/\v in {\xo/\xi/{\tau_{\mathrm{ctrl}}}/{140\,ns}, \xi/\xii/{\tau_{\mathrm{link}}}/{$\le$326\,ns},
                         \xii/\xiii/{\tau_{\mathrm{dec}}}/{308\,ns}, \xiii/\xiv/{\tau_{\mathrm{link}}}/{$\le$326\,ns}} {
  \draw[dimn] (\a+0.02,0.48) -- (\b-0.02,0.48);
  \node[anchor=north, inner sep=1.5pt, align=center] at ({(\a+\b)/2},0.44) {$\t$\\ \v};
}
\end{scope}
\end{tikzpicture}
    \caption{\capsec{Decoding and control background (\S\ref{sec:bg-realtime}--\ref{sec:bg-control})}{\textbf{(a)}~$N$ controllers share a clock and triggers; syndromes flow into a decoder (incast), and each outcome returns to its patch, here ctrl~3 and~4 (multicast). \textbf{(b)}~Figure~\ref{fig:bg-loop}c's reaction time, to scale for Willow and Helios's p99 decode at $d{=}9$.}}
    \label{fig:bg-system}
\end{figure*}
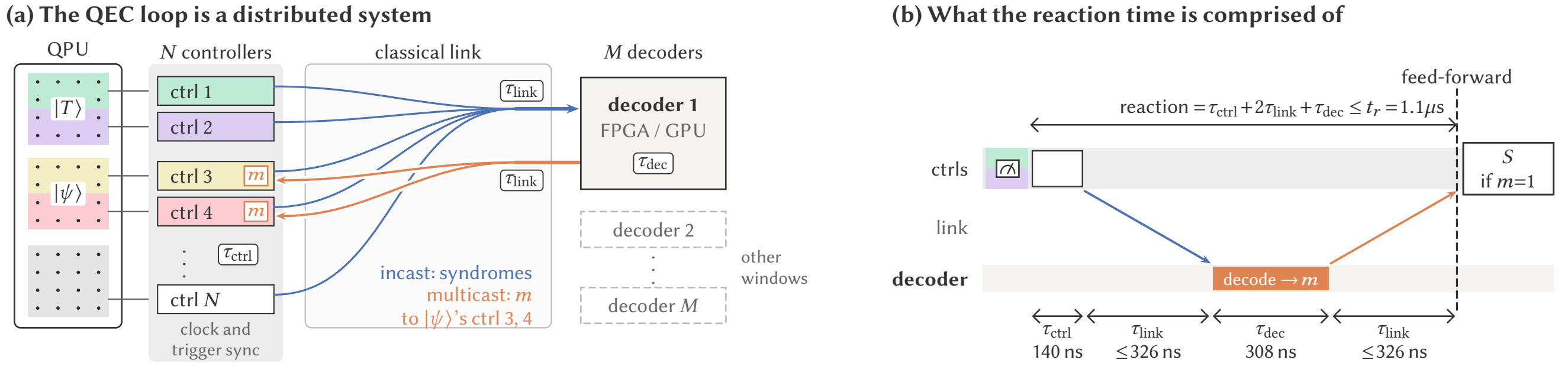
\section{Background}
\label{sec:background}

\subsection{Quantum Error Correction}
\label{sec:bg-qec}

\myparagraph{Encoding and distance}
QEC encodes one \emph{logical} qubit into many physical qubits and repeatedly measures \emph{stabilizers}, parity checks that reveal errors without collapsing the encoded state; a larger code distance $d$ tolerates more faults at the price of more qubits~\cite{shor_1995, terhal2015quantum, fowloer2012surface}.
At the distances useful computations need~\cite{gidney2021how, Beverland_2022}, a logical qubit is a \emph{patch} of a few hundred physical qubits, more than one controller can drive, so several controllers share it (Figures~\ref{fig:bg-loop}b and~\ref{fig:bg-system}a).
Our default is the rotated surface code at $d \in \{9, 17\}$, the target of superconducting roadmaps.
As the contrast we take the bivariate-bicycle gross code, a quantum low-density parity-check (qLDPC) code that packs $12$ logical qubits into $288$ physical ones with long-range checks that a planar layout cannot host~\cite{bravyi2024gross}.

\myparagraph{The correction loop}
Every \emph{round} measures all stabilizers by reading out the ancilla qubits into a classical bitstring, the \emph{syndrome}, from which a decoder infers the most likely errors (Figure~\ref{fig:bg-loop}c, steps~1--2).
On superconducting hardware a round lasts $1.0$--$3.2$\,\textmu s (Table~\ref{tab:mot-cycles}) and rounds repeat for the logical qubit's lifetime~\cite{google2023suppressing, google2025below}, so a logical qubit is a stream of syndromes that must be consumed at the rate it is produced.
\emph{Lattice surgery} builds a logical gate from the same rounds: it measures a joint operator of adjacent patches over $d$ rounds, so a \emph{logical operation} lasts $d$ rounds and ends in a \emph{logical measurement}~\cite{horsman2012surface, litinski2019game}.
BB codes perform in-block gates as code automorphisms and measure joint logical operators by \emph{qLDPC surgery}, which attaches an auxiliary system for ${\sim}d$ rounds~\cite{cross2024improved, williamson2024gauging, yoder2025tourgrossmodularquantum}; we write \emph{surgery} for both.

\myparagraph{Pauli frames and logical outcomes}
Corrections are never emitted as pulses, which would inject fresh gate errors; the decoder tracks them in a classical \emph{Pauli frame} and folds them into the interpretation of later measurements~\cite{decoding_2023, fowloer2012surface}.
What it returns is one bit per logical measurement (Figure~\ref{fig:bg-loop}b)~\cite{framework_stim_2021, google2025below}, and only a \emph{feed-forward point} waits on it: the scheduled moment at which a logical measurement's outcome selects the next logical operation, its \emph{branch}, such as the $S$ correction after a $T$ gate (Figure~\ref{fig:bg-loop}a)~\cite{litinski2019game, decoding_2023, chen2026qecstack}.
A controller holds these pending bits, and the branch each one selects, as its \emph{decision state}.

\challenge{1}[Atomic multicast]{Every controller of a patch must hold the current outcome bit before the same feed-forward point, and tell it apart from the previous one.}
\begin{table}[t]
\centering
\caption{\capsec{QEC round periods (\S\ref{sec:bg-qec})}{Bold marks each vendor's promoted code, \textsc{n/a} a code the lattice cannot host natively; IQM's BB entry stands in for its Tile codes~\cite{steffan2025tile}.}}
\label{tab:mot-cycles}
\scriptsize
\setlength{\tabcolsep}{2.2pt}
\begin{tabular}{lrrrrrr}
\toprule
& & & \multicolumn{4}{c}{Round period $t_r$ per code} \\
\cmidrule(lr){4-7}
Platform & $t_{2Q}$ & $t_{M+R}$ & Surface & Color & Hvy-hex & BB \\
\midrule
Google Willow~\cite{google2025below} & 42\,ns & 0.86\,\textmu s & \textbf{1.10}\,\textmu s & 1.16\,\textmu s & 2.13\,\textmu s & 2.02\,\textmu s \\
IBM Nighthawk~\cite{ibm2026miami, sundaresan2023matching} & 70\,ns & 0.77\,\textmu s & 1.15\,\textmu s & 1.26\,\textmu s & 2.20\,\textmu s & \textsc{n/a} \\
IBM Loon (proj.)~\cite{ibm2025qdc} & 70\,ns & 0.62\,\textmu s & 1.00\,\textmu s & 1.11\,\textmu s & 1.90\,\textmu s & \textbf{1.73}\,\textmu s \\
Rigetti Ankaa-2~\cite{caune2024demonstrating} & 72\,ns & 1.28\,\textmu s & \textbf{1.65}\,\textmu s & 1.79\,\textmu s & 3.22\,\textmu s & 3.07\,\textmu s \\
IQM Garnet~\cite{iqm2024garnet} & 40\,ns & 0.98\,\textmu s & 1.22\,\textmu s & 1.26\,\textmu s & 2.36\,\textmu s & \textbf{2.24}\,\textmu s \\
\bottomrule
\end{tabular}
\end{table}

Each bit has one producer, the decoder of its patch, and the compiled program fixes its readers and when they read it.

\observation{1}[Controller-resident decisions]{Decision state can live at the controllers, partitioned by patch, each entry with one writer and one reader.}

\subsection{Real-Time Decoding}
\label{sec:bg-realtime}

\myparagraph{Throughput and reaction time}
A real-time decoder is bound by two constraints~\cite{decoding_2023}.
The first is \emph{throughput}: the decoder must process rounds at the rate the machine produces them, or undecoded rounds accumulate and the program slows exponentially in the backlog (Figure~\ref{fig:bg-loop}c, step~2)~\cite{terhal2015quantum}.
The second is \emph{reaction time}~$R$: at a feed-forward point the next logical operation waits from the last measurement until the decoded bit reaches the controllers, so this delay sets the machine's logical clock.
It sums the time controllers take to turn readout into syndrome bits and agree on the branch, two link trips, and decoding: $R = \tau_{\mathrm{ctrl}} + 2\tau_{\mathrm{link}} + \tau_{\mathrm{dec}}$ (Figure~\ref{fig:bg-system}b).

\myparagraph{Decoders and windows}
Decoding runs on dedicated accelerators, FPGAs~\cite{barber2025realtime, ibm2025qdc, wu2025microblossom} and GPUs attached over NVQLink~\cite{nvidia2025nvqlink, nvidia2026cudaqqec}, with latencies from $0.3$--$0.5$\,\textmu s per patch on FPGAs to ${\sim}2.1$\,\textmu s on a GPU at $d{=}13$ (Table~\ref{tab:req-decoders}).
Splitting the syndrome history into overlapping windows lets decoders work concurrently~\cite{skoric2023parallel}, so decoding is poolable if a window's syndromes reach its decoder in time.

\challenge{2}[Sub-round reaction latency]{The link must carry syndromes to the decoder and the bit back within what decoding leaves of a round, in the tail.}

In the fastest loop measured end to end on hardware, $77\%$ of the $550$\,ns reaction time is the classical plane and $124$\,ns the decode~\cite{yang2026nndecoder}, so the transport dominates.
Since the bit at a feed-forward point depends on the preceding rounds, nothing can be prefetched, and pulling the bit pays two traversals where pushing it pays one.

\observation{2}[Scheduled push]{The transport takes most of the reaction time, so the link should push each bit to its controllers on the compiled schedule.}

\subsection{The Classical Control Stack}
\label{sec:bg-control}

\myparagraph{Controllers and their density}
Syndromes are produced and outcome bits consumed by FPGA-based controllers that synthesize each qubit's pulses and digitize its readout at nanosecond granularity~\cite{xu2021qubic, yang2022FPGA, vora2024ml}.
One controller covers only tens of qubits, a density set by analog channel counts: $6$--$40$ per board or chassis today, and $64$ on dedicated readout units~\cite{fruitwala2023qubic2, zhinst2025shfqc, qm2023opx1000, qblox2025cluster}.
These densities rise with each generation, so Table~\ref{tab:mot-controllers} counts endpoints at today's $28$, at the $64$ that readout already reaches, and at the $128$ of the next generation.
Synchronization fabrics distribute a common clock and triggers to all controllers, so all pulses fire on one timeline (Figure~\ref{fig:bg-system}a)~\cite{zhinst2025shfqc, qm2023opx1000, multifpga2025aurora}.

\begin{table}[t]
\centering
\caption{\capsec{Fabric endpoints (\S\ref{sec:bg-control})}{Controllers a near-term machine needs at $q$ qubits each; we plan for $q{=}64$.}}
\label{tab:mot-controllers}
\scriptsize
\setlength{\tabcolsep}{3.5pt}
\begin{tabular}{llrrrrr}
\toprule
& & & & \multicolumn{3}{c}{Endpoints at $q$ qubits/controller} \\
\cmidrule(lr){5-7}
Code & $d$ & $N_L$ & $N_{\text{phys}}$ & $q{=}28$ & $q{=}64$ & $q{=}128$ \\
\midrule
Surface & 9 & 10--30 & 1{,}610--4{,}830 & 58--173 & 26--76 & 13--38 \\
Surface & 17 & 10 & 5{,}770 & 207 & 91 & 46 \\
BB gross & 12 & 12--36 & 288--864 & 11--31 & 5--14 & 3--7 \\
\bottomrule
\end{tabular}
\end{table}

\challenge{3}[Dynamic fan-in and fan-out]{Every round, the link must gather syndromes from tens of controllers into a few decoders and return each bit to a set of controllers that changes with every logical operation.}

Surgery redraws both the controllers each bit goes to and the controller-to-decoder binding every few microseconds.
PCIe, the usual accelerator link, is a host-rooted tree with $8$--$16$ root ports and host-mediated peer paths, too few for this pattern~\cite{neugebauer2018pcie}.

\observation{3}[A routed fabric]{The loop needs a routed fabric of peer controllers and decoders.}

\subsection{Compute Express Link (CXL) 3.1}
\label{sec:bg-cxl}

\myparagraph{Protocols and coherence}
CXL is an open interconnect on the PCIe physical layer with three sub-protocols: \texttt{CXL.io} for discovery and configuration, \texttt{CXL.cache} for devices to cache remote memory coherently, and \texttt{CXL.mem}, which lets hosts and, since CXL~3.1, peer devices access device-attached memory with plain loads and stores~\cite{cxl31_spec, dassharma2024cxl}.
Multi-host sharing rests on \emph{back-invalidation} (HDM-DB): a coherency agent on the memory device tracks which peers hold a line and revokes their copies with snoops (\texttt{BISnp}) when it is written, and each sharer re-reads on its next access~\cite{cxl31_spec, lefort2026c3}.

\myparagraph{Port-based routing}
In CXL~3.1, port-based routing (PBR) replaces the PCIe tree: each edge port carries a 12-bit identifier, up to $4{,}096$ endpoints span cascaded switches in arbitrary topologies, and peers reach each other directly, without a host in the path~\cite{an2026xerxes, panmnesia2026cxlswitch}.

\myparagraph{What it was built for}
These mechanisms were designed for datacenter memory pooling, where aggregate throughput and average latency matter and reconfiguration is rare, and three of their properties sit badly with a real-time loop.
Coherence signals \emph{values}, so an event such as ``measurement $m$ is decoded'' has to travel inside the data itself.
Coherent access latency depends on line state: a line under invalidation blocks, and a read racing a write invokes conflict resolution~\cite{lefort2026c3}.
And rebinding an endpoint through the fabric manager is a hot-add, which waits at least $100$\,ms after link-up~\cite{pcie6_spec}.

\challenge{4}[Built for memory pooling]{CXL was built for memory pooling: its coherent accesses carry no events and vary in latency, and its fabric manager rebinds far slower than surgery redraws decoding windows.}

Observation~1 sidesteps all three: a controller-resident entry needs only an addressed, line-atomic write, which \texttt{CXL.mem} stores over PBR supply peer to peer, and \S\ref{sec:design} builds the rest on top.

\observation{4}[Stores carry the loop]{CXL~3.1's plain peer-to-peer stores can carry the loop, with versions, a check at the feed-forward point, and fast rebinding built on top.}

\begin{table}[t]
\centering
\caption{\capsec{Decoder latency (\S\ref{sec:req-latency})}{Delay from the last syndrome to the result. Per-round figures divide it by $d$, so they bound only throughput. $^\dagger$End to end on hardware, with transport.}}
\label{tab:req-decoders}
\scriptsize
\setlength{\tabcolsep}{3pt}
\begin{tabular}{llrrr}
\toprule
Decoder & Platform & Scale & Latency & Per round \\
\midrule
\multicolumn{5}{l}{\emph{Ours: cycle-accurate RTL, batch, no transport}} \\
Helios~\cite{liyanage2023helios} & V80 & $d{=}9$ & $1.51$\,\textmu s & $168$\,ns \\
\quad decode stage & V80 & $d{=}9$ & $184$\,/\,$308$\,ns & \\
Micro Blossom~\cite{wu2025microblossom} & V80 & $d{=}9$ & $772$\,ns & $86$\,ns \\
\midrule
\multicolumn{5}{l}{\emph{Reported}} \\
Micro Blossom~\cite{wu2025microblossom} & FPGA & $d{=}9$, stream & $0.37$\,\textmu s & \\
Relay-BP~\cite{ibm2025qdc} & FPGA & qLDPC & ${<}480$\,ns & \\
CUDA-Q QEC~\cite{nvidia2026cudaqqec} & GPU & $d{=}13$ & ${\sim}2.1$\,\textmu s & \\
DECONET~\cite{liyanage2025deconet} & $5{\times}$FPGA & $d{=}5$, $16$--$36$ LQ & $1.65$--$1.85$\,\textmu s & \\
NN decoder$^\dagger$~\cite{yang2026nndecoder} & FPGA & $d{=}3$ & $550$\,ns & \\
Google$^\dagger$~\cite{google2025below} & --- & $d{=}7$ & tens of \textmu s & \\
\bottomrule
\end{tabular}
\end{table}

\section{Requirements for Real-Time QEC}
\label{sec:requirements}

What must a classical control plane do to keep a fault-tolerant machine running?
We derive four requirements from the physics and the workload, in order of structural complexity: the first two hold for a single controller talking to a single decoder, and the last two add many controllers and decoders.
Our scenario throughout is the near-term machine of Table~\ref{tab:mot-controllers}, a few thousand physical qubits; we extrapolate to larger machines only where the trend is unambiguous.

\subsection{Tail-Bounded Latency}
\label{sec:req-latency}
\label{sec:mot-latency}

We first assume the simplest setup, one controller and one decoder, where both constraints of \S\ref{sec:bg-realtime} already bind and reaction time is the harder one, since a pipelined decoder sustains throughput without finishing any round within its own period.
The round sets the reaction time's scale: composing measured gate, measurement, and reset durations with each code's stabilizer circuit~\cite{swierkowska2025eccentric} gives the periods of Table~\ref{tab:mot-cycles}, with circuit depth dominating the spread.

\myparagraph{What decoding costs}
A reaction held within one round adds at most $1/d$ to the logical clock, so we budget it at one round period and charge decoding first.
On our V80, Helios's decode stage takes $184$\,ns at the median and $308$\,ns at p99 over $50{,}000$ sampled $d{=}9$ syndromes at physical error rate $p{=}10^{-3}$; its full $1.51$\,\textmu s path is mostly a native interface serializing request and correction (Table~\ref{tab:req-decoders}).
We budget that p99 because decoding time is right-skewed: Helios's slowest sample takes $3.5\times$ its median, and Micro Blossom's $1\%$-tolerant cutoff is $54\times$ its mean~\cite{wu2025microblossom}.
The budget is still a floor, since each sub-microsecond entry decodes one patch, while DECONET takes $1.65$--$1.85$\,\textmu s for $16$--$36$ logical qubits~\cite{liyanage2025deconet}, at or above a surface-code round.
Charging the promoted surface-code rounds of Table~\ref{tab:mot-cycles} for that $0.31$\,\textmu s, for $50$\,ns to turn readout into bits, and for $90$\,ns in which the patch agrees on the branch leaves $0.65$--$1.2$\,\textmu s for transport in both directions; the gross code's longer rounds, charged for Relay-BP's $0.48$\,\textmu s~\cite{ibm2025qdc} instead, leave $1.1$--$1.6$\,\textmu s for transport.

\finding{1}[A sub-microsecond link budget]{With decoding budgeted at its tail, the link keeps $0.65$--$1.6$\,\textmu s of a round for both directions and must meet that bound in its own tail.}

\begin{table}[t]
\centering
\caption{\capsec{Transport round trips (\S\ref{sec:req-latency})}{A $64$-B message out and back, the shape of the QEC loop. Writes are ping-pongs turned around by the far side; reads and RPCs are single round trips, PCIe timed in the issuing FPGA; the CXL and NVQLink rows are cited medians.}}
\label{tab:req-transports}
\scriptsize
\setlength{\tabcolsep}{2.5pt}
\begin{tabular}{llr}
\toprule
Transport & Setup & Round trip \\
\midrule
\multicolumn{3}{l}{\emph{Load/store}} \\
CXL load~\cite{gholkar2026vistara} & host to CXL device memory & $0.17$--$0.40$\,\textmu s \\
\midrule
\multicolumn{3}{l}{\emph{Host-rooted PCIe, issued by an FPGA}} \\
Read of host memory & V80 to DRAM via the root complex & $0.92$\,\textmu s \\
Read of a peer FPGA & V80 to U280 memory, peer to peer & $1.75$\,\textmu s \\
\midrule
\multicolumn{3}{l}{\emph{FPGA to GPU}} \\
NVQLink, transport only~\cite{nvidia2026cudaqrealtime, caldwell2025nvqlink} & RFSoC to GPU via ConnectX-7 & $2.9$\,\textmu s \\
\midrule
\multicolumn{3}{l}{\emph{ASIC NIC, host to host}} \\
RDMA read or write & ConnectX-7, direct $200$G cable & $2.2$\,\textmu s \\
Kernel-bypass RPC (eRPC~\cite{kalia2019erpc}) & ConnectX-7, $200$G, DPDK & $5.7$\,\textmu s \\
\midrule
\multicolumn{3}{l}{\emph{FPGA to FPGA}} \\
Aurora 64B/66B, raw serial link & two U280s, direct cable, $4{\times}25$G lanes & $0.40$\,\textmu s \\
RDMA read, RoCE stack in the FPGA & two U280s, $100$G Ethernet switch & $5.2$\,\textmu s \\
\bottomrule
\end{tabular}
\end{table}

\myparagraph{Where today's transports stand}
At QEC message sizes each transport's small-message floor dominates: one controller's syndrome is $4$--$8$\,B of hard bits or $64$--$128$\,B with $16$-bit soft readout, one or two $64$-B lines, and even the whole near-term machine's per-round syndrome is $100$--$360$\,B.
Table~\ref{tab:req-transports} measures that floor as a $64$-B round trip, the shape of the loop.
Against the $0.65$--$1.2$\,\textmu s left for both directions, only a CXL load, with tails comparable to local DRAM~\cite{gholkar2026vistara, sun2023demystifying}, and a raw serial link fit every round; all transports with a host, a NIC, or a network stack in the path miss before fan-in is considered.
The stack sets the cost: a RoCE stack in the FPGA takes thirteen times the round trip of a raw Aurora link between the same two cards, and Aurora buys its speed by offering no addressing, routing, or reliability (\S\ref{sec:design-additions}).

\myparagraph{What a late loop costs}
Since a bit that misses the feed-forward point costs a whole round, each dependent $T$ gate loses $\lceil R/t_r \rceil - 1$ rounds while all patches keep running QEC and accumulating logical error~\cite{khalid2025decoderlatency}: at $d{=}9$ on Willow, the measured transports miss one to five rounds and slow the logical clock by $1.1$--$1.5\times$ (Figure~\ref{fig:intro-late}).
Restoring the failure probability means raising $d$, which divides the per-round logical error rate by $\Lambda = 2.14$ per step of two on Willow~\cite{google2025below} but grows a patch's $2d^2{-}1$ physical qubits quadratically.
For a code sized without slack, any miss forces $d{=}11$, $1.5\times$ the qubits; the step is coarse, and only a loop that misses ten rounds or more forces $d{=}13$.
At $d{=}17$ the transports cost $1.06$--$1.3\times$ on the clock and $1.25\times$ in qubits ($d{=}19$).

\requirement{1}[Tail-bounded latency]{Sustain the syndrome throughput, and hold the reaction time at feed-forward points within one round period, leaving $t_r - \tau_{\mathrm{ctrl}} - \tau_{\mathrm{dec}} \approx 0.65$--$1.6$\,\textmu s for transport in the tail.}

\subsection{Decision Delivery}
\label{sec:req-frame-access}

\myparagraph{The rate of decisions}
The decoder returns one bit per logical measurement (\S\ref{sec:bg-qec}), so a patch produces one outcome per logical operation of $d$ rounds, and only a feed-forward point waits on it~\cite{litinski2019game, decoding_2023}.
The controller reads its decision state once, at the scheduled feed-forward point, so the fabric sits on the write path only, and a late write costs the patch one round, provided the controller detects the miss.

\myparagraph{One copy per controller}
Each controller of the patch, three at $d{=}9$ and ten at $d{=}17$ (Table~\ref{tab:mot-controllers}), keeps its own copy, written by one decoder and read by that controller alone (Observation~1).
Each copy therefore needs one addressed write that leaves the others untouched.

\myparagraph{What the write must carry}
Since a controller reads its copy once, at the feed-forward point, the write must arrive whole and identify the logical measurement it settles.
It can then tell the current outcome from the previous one and detect a missing one.

\begin{figure}[t]
    \centering
    \definecolor{qInk}{HTML}{333333}
\definecolor{qMuted}{HTML}{666666}
\definecolor{qBit}{HTML}{DD8452}
\definecolor{qErr}{HTML}{C44E52}
\definecolor{qOk}{HTML}{3F8F5A}
\definecolor{qCtrlC}{HTML}{F3EDC3}%
\definecolor{qCtrlD}{HTML}{FDCCD2}%
\begin{tikzpicture}[x=1cm, y=1cm, line cap=round,
    every node/.style={font=\sffamily\fontsize{6}{7}\selectfont, text=qInk},
    act/.style={draw=qInk, line width=0.45pt, fill=white, inner sep=0pt},
    wait/.style={draw=qMuted, line width=0.4pt, pattern=north east lines, pattern color=qMuted},
    bit/.style={qBit, line width=0.6pt, -{Stealth[length=2.6pt]}},
    verdict/.style={anchor=west, align=left, text width=3.25cm, inner sep=0pt}]
\def\tick{3.35}
\def\qrow#1{%
  \fill[qCtrlC] (0.60,#1+0.50) rectangle (3.80,#1+0.72);
  \fill[qCtrlD] (0.60,#1+0.22) rectangle (3.80,#1+0.44);
  \node[anchor=east] at (0.57,#1+0.61) {ctrl 3};
  \node[anchor=east] at (0.57,#1+0.33) {ctrl 4};
  \draw[qInk, line width=0.5pt, dash pattern=on 2pt off 1.5pt] (\tick,#1+0.12) -- (\tick,#1+0.82);
  \draw[bit] (2.70,#1+0.94) -- (2.70,#1+0.73);
  \draw[bit] (3.62,#1+0.00) -- (3.62,#1+0.21);
}
\qrow{2.0}
\node[anchor=south, inner sep=1pt] at (\tick,2.86) {feed-forward};
\node[anchor=east, text=qBit] at (2.64,2.88) {$m$ on time};
\node[anchor=north, text=qBit, inner sep=0.5pt] at (3.62,1.99) {late};
\draw[act] (3.85,2.50) rectangle (4.95,2.72); \node at (4.40,2.61) {$S$};
\draw[act, draw=qErr] (3.85,2.22) rectangle (4.95,2.44); \node[text=qErr] at (4.40,2.33) {old $m$};
\node[verdict, text=qErr] at (5.10,2.47) {\textbf{(a) No tag.} Ctrl~4 branches on the previous bit: wrong, and silent.};
\qrow{1.0}
\draw[act] (3.85,1.50) rectangle (4.95,1.72); \node at (4.40,1.61) {$S$};
\draw[wait] (3.85,1.22) rectangle (4.95,1.44);
\node[fill=white, inner sep=0.4pt] at (4.40,1.33) {QEC};
\node[verdict, text=qErr] at (5.10,1.47) {\textbf{(b) Tag, checked alone.} Ctrl~4 waits, ctrl~3 applies $S$: half the patch.};
\qrow{0.0}
\draw[wait] (3.85,0.50) rectangle (4.95,0.72);
\draw[wait] (3.85,0.22) rectangle (4.95,0.44);
\node[fill=white, inner sep=0.4pt] at (4.40,0.61) {QEC};
\node[fill=white, inner sep=0.4pt] at (4.40,0.33) {QEC};
\draw[white, line width=2pt] (3.47,0.33) -- (3.47,0.59);
\draw[qOk, line width=0.7pt, -{Stealth[length=2.4pt]}] (3.47,0.33) -- (3.47,0.61);
\node[verdict, text=qOk] at (5.10,0.47) {\textbf{(c) Tag + trigger.} Ctrl~4 raises a miss; the whole patch waits one round.};
\end{tikzpicture}
    \caption{\capsec{Agreeing on a late bit (\S\ref{sec:req-frame-access})}{Two controllers of $|\psi\rangle$'s patch; ctrl~4's copy of $m$ is late.}}
    \label{fig:req-late-copy}
\end{figure}
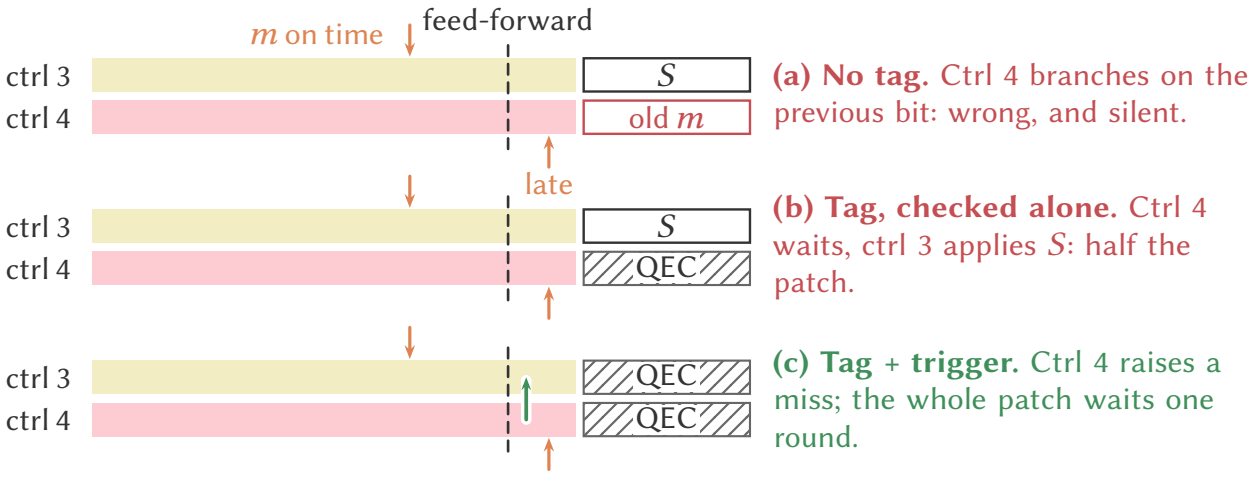

\myparagraph{A miss must stop the whole patch}
Detecting a miss is not enough when only some copies are late: a controller that waits while its neighbour branches applies $S$ to half the patch (Figure~\ref{fig:req-late-copy}b).
The patch's controllers must therefore decide together, so that a miss at any one of them makes all controllers of the patch run one more round (Figure~\ref{fig:req-late-copy}c), and that decision must fit within the round.

\finding{2}[One write per copy]{Each logical measurement costs one self-identifying write per controller of its patch, and one miss stops the whole patch.}

\requirement{2}[Decision delivery]{Deliver each outcome as one addressed, atomic, self-identifying write to every controller of the patch before the feed-forward point; if any copy misses, the whole patch waits one round.}

\subsection{Synchronized Incast}
\label{sec:req-fanin}
\label{sec:mot-bandwidth}
\label{sec:mot-surgery}

\myparagraph{Many-to-many aggregation}
A $d{=}9$ patch spans three $64$-qubit controllers and a $d{=}17$ patch ten (Table~\ref{tab:mot-controllers}), and decoders are plural too, from parallel engines on one FPGA~\cite{liyanage2023helios} to DECONET's five boards~\cite{liyanage2025deconet}, so the forward path is an $N{\to}M$ aggregation with $M \leq 5$.

\myparagraph{Constant, synchronized traffic}
Since each stabilizer yields one bit per round whether or not anything went wrong, the syndrome stream has \emph{zero} variance: $80$ and $288$ bits per patch per round at $d{=}9$ and $17$, measured from Stim circuits~\cite{framework_stim_2021}.
Rounds are synchronized across the machine; as a result, the fabric sees the same all-at-once incast every $t_r$: a decoder cannot begin until the slowest fragment has landed, and a message-based transport pays its per-message cost once per stream at the decoder.
The volume itself is modest: $0.8$--$2.9$\,Gbps for the near-term machine, and $13$--$46$\,Gbps with $16$-bit soft readout, which any modern link carries.

\myparagraph{Routing that is not static}
Between logical operations the $N{\to}M$ mapping is static; surgery changes that, merging the decoding windows of the patches it joins for ${\sim}d$ rounds and splitting them again~\cite{horsman2012surface, herzog2025latticesurgerycompilationsurface, cross2024improved}.
A BB block is already decoded as a whole, so its automorphism gates leave the mapping untouched, and only its surgery steps rewrite it.
In a time-stepped simulation of surface-code surgery with the primitives of Table~\ref{tab:mot-cycles}~\cite{swierkowska2025eccentric}, a merged round lasts as long as an ordinary one, and the decoder that takes the merged window receives $2.1\times$ the syndrome bits of one patch per round: $170$ instead of $80$ at $d{=}9$ and $594$ instead of $288$ at $d{=}17$.
The controller-to-decoder mapping is thus rewritten every few microseconds, where traffic peaks, and parallel-window decoding adds decoder-to-decoder traffic~\cite{skoric2023parallel}.

\finding{3}[Constant, synchronized incast]{Every round brings the same incast from tens of controllers onto a few decoders, whose binding changes with each surgery step.}

\requirement{3}[Synchronized incast]{Aggregate a synchronized, constant-rate incast from $N$ up to a few hundred controllers onto $M \leq 5$ decoders, under a routing assignment that is rewritten at surgery boundaries.}

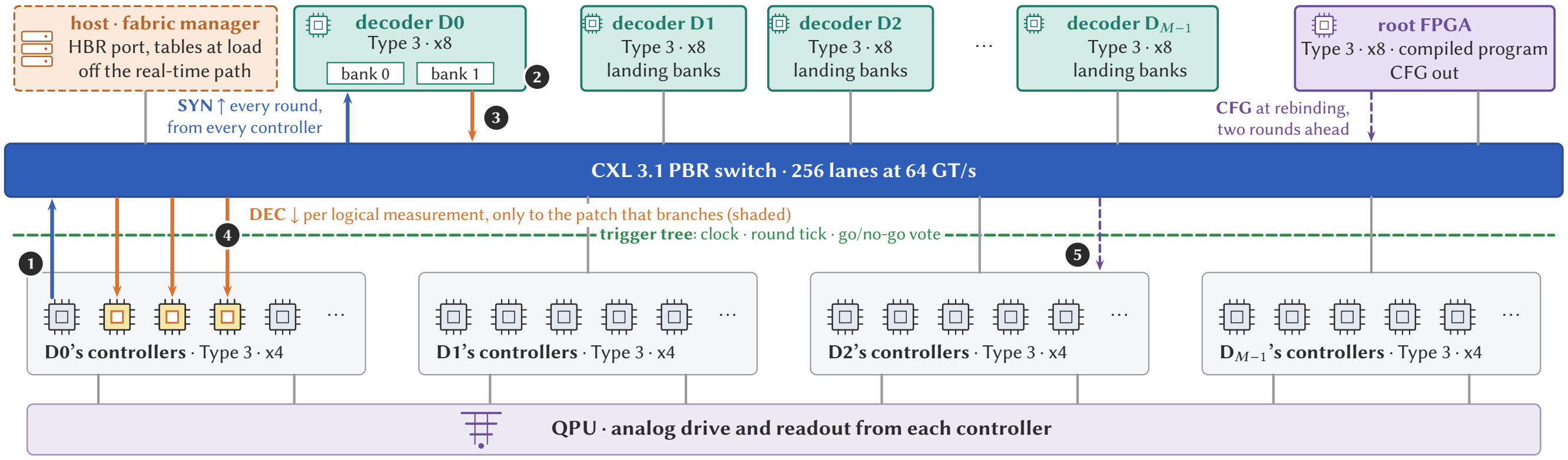
\begin{figure*}[t]
    \centering
    \definecolor{qInk}{HTML}{2B2B2B}
\definecolor{qMuted}{HTML}{6E6E6E}
\definecolor{qGrid}{HTML}{9A9A9A}
\definecolor{qSyn}{HTML}{3A64B0}
\definecolor{qBit}{HTML}{D9732E}
\definecolor{qSwF}{HTML}{2E5EB8}
\definecolor{qDecF}{HTML}{D3ECE6}\definecolor{qDecE}{HTML}{1F7A6C}
\definecolor{qRootF}{HTML}{E8E0F4}\definecolor{qRootE}{HTML}{6A4C9C}
\definecolor{qHostF}{HTML}{FBEADB}\definecolor{qHostE}{HTML}{B5652A}
\definecolor{qCtl}{HTML}{E4E9F1}
\definecolor{qWin}{HTML}{F5F6F8}
\definecolor{qQpu}{HTML}{EDEAF4}
\definecolor{qPatch}{HTML}{F6E7A8}
\definecolor{qOk}{HTML}{2F8A4E}
\providecommand{\qstep}[3]{%
  \node[circle, fill=qInk, text=white, inner sep=0.6pt, minimum size=8.5pt, draw=white, line width=0.8pt,
        font=\sffamily\bfseries\fontsize{5.6}{6}\selectfont] at (#1,#2) {#3};}
\providecommand{\qchip}[5]{%
  \draw[#5, line width=0.45pt, fill=#4, rounded corners=0.4pt] ({#1-#3},{#2-#3}) rectangle ({#1+#3},{#2+#3});
  \foreach \t in {-0.55,0,0.55} {
    \draw[#5, line width=0.4pt] ({#1+\t*#3},{#2+#3}) -- ({#1+\t*#3},{#2+1.35*#3});
    \draw[#5, line width=0.4pt] ({#1+\t*#3},{#2-#3}) -- ({#1+\t*#3},{#2-1.35*#3});
    \draw[#5, line width=0.4pt] ({#1-#3},{#2+\t*#3}) -- ({#1-1.35*#3},{#2+\t*#3});
    \draw[#5, line width=0.4pt] ({#1+#3},{#2+\t*#3}) -- ({#1+1.35*#3},{#2+\t*#3});
  }
  \draw[#5, line width=0.3pt] ({#1-0.45*#3},{#2-0.45*#3}) rectangle ({#1+0.45*#3},{#2+0.45*#3});}
\providecommand{\qserver}[2]{%
  \foreach \k in {0,1,2} {
    \draw[qHostE, line width=0.45pt, fill=white, rounded corners=0.6pt] ({#1-0.17},{#2-0.20+\k*0.14}) rectangle ({#1+0.17},{#2-0.09+\k*0.14});
    \fill[qHostE] ({#1+0.10},{#2-0.145+\k*0.14}) circle (0.45pt);
  }}
\providecommand{\qfridge}[2]{%
  \foreach \w/\dy in {0.22/0.17,0.17/0.05,0.12/-0.07} \draw[qRootE, line width=0.7pt] ({#1-\w},{#2+\dy}) -- ({#1+\w},{#2+\dy});
  \draw[qRootE, line width=0.4pt] ({#1-0.07},{#2+0.17}) -- ({#1-0.07},{#2-0.18}) ({#1+0.07},{#2+0.17}) -- ({#1+0.07},{#2-0.18});
  \fill[qRootE] ({#1},{#2-0.20}) circle (0.9pt);}
\begin{tikzpicture}[x=1cm, y=1cm, line cap=round,
    every node/.style={font=\sffamily\fontsize{6.4}{7.6}\selectfont, text=qInk},
    dec/.style={draw=qDecE, line width=0.7pt, rounded corners=1.5pt, fill=qDecF, align=center, inner sep=2pt},
    ttl/.style={font=\sffamily\bfseries\fontsize{6.8}{8}\selectfont},
    small/.style={font=\sffamily\fontsize{5.8}{6.8}\selectfont},
    wire/.style={qGrid, line width=0.8pt},
    syn/.style={qSyn, line width=1.2pt, -{Stealth[length=3.8pt]}},
    bit/.style={qBit, line width=1.2pt, -{Stealth[length=3.8pt]}},
    cfg/.style={qRootE, line width=0.8pt, dash pattern=on 2.2pt off 1.5pt, -{Stealth[length=3.4pt]}}]

\draw[qSwF!80!black, line width=0.6pt, rounded corners=2pt, fill=qSwF] (0,2.95) rectangle (17.5,3.55);
\node[ttl, text=white] at (8.75,3.25) {CXL 3.1 PBR switch \textperiodcentered{} 256 lanes at 64 GT/s};

\node[draw=qHostE, line width=0.6pt, dash pattern=on 2pt off 1.5pt, rounded corners=1.5pt, fill=qHostF,
      minimum width=2.95cm, minimum height=0.95cm] (host) at (1.58,4.62) {};
\node[align=center] at (1.80,4.62) {\textbf{\textcolor{qHostE}{host \textperiodcentered{} fabric manager}}\\HBR port, tables at load\\off the real-time path};
\qserver{0.36}{4.62}
\node[dec, minimum width=2.6cm, minimum height=0.95cm] (d0) at (4.55,4.62) {};
\node[ttl, text=qDecE] at (4.55,4.92) {decoder D0};
\qchip{3.52}{4.88}{0.10}{white}{qDecE}
\node at (4.55,4.66) {Type 3 \textperiodcentered{} x8};
\foreach \b/\x in {0/3.62,1/4.63} {
  \draw[qDecE, line width=0.4pt, fill=white] (\x,4.22) rectangle (\x+0.86,4.46);
  \node[small] at (\x+0.43,4.34) {bank \b};
}
\foreach \j/\x in {1/7.40,2/9.50} {
  \node[dec, minimum width=1.85cm, minimum height=0.95cm] (d\j) at (\x,4.62)
    {\textbf{\textcolor{qDecE}{decoder D\j}}\\Type 3 \textperiodcentered{} x8\\landing banks};
  \qchip{\x-0.80}{4.90}{0.08}{white}{qDecE}
}
\node at (11.0,4.62) {$\cdots$};
\node[dec, minimum width=2.25cm, minimum height=0.95cm] (dM) at (12.50,4.62) {};
\node[align=center] at (12.64,4.62) {\textbf{\textcolor{qDecE}{decoder D$_{M-1}$}}\\Type 3 \textperiodcentered{} x8\\landing banks};
\qchip{11.56}{4.90}{0.08}{white}{qDecE}
\node[draw=qRootE, line width=0.7pt, rounded corners=1.5pt, fill=qRootF, align=center, inner sep=2pt,
      minimum width=2.9cm, minimum height=0.95cm] (root) at (15.95,4.62)
  {\textbf{\textcolor{qRootE}{root FPGA}}\\Type 3 \textperiodcentered{} x8 \textperiodcentered{} compiled program\\CFG out};
\qchip{14.82}{4.88}{0.10}{white}{qRootE}
\foreach \n in {host,d1,d2,dM} \draw[wire] (\n.south) -- (\n.south |- 0,3.55);
\draw[wire] (root.south) ++(0.6,0) -- ++(0,-0.59);

\draw[qOk, line width=0.9pt, dash pattern=on 3pt off 1.5pt] (0.1,2.52) -- (17.4,2.52);
\node[small, text=qOk, fill=white, inner sep=1.2pt] at (8.60,2.52) {\textbf{trigger tree}: clock \textperiodcentered{} round tick \textperiodcentered{} go/no-go vote};

\def\wy{0.95}\def\cy{1.40}\def\ch{0.40}
\foreach \w/\x/\nm in {0/0.25/D0, 1/4.65/D1, 2/9.05/D2, 3/13.45/D$_{M-1}$} {
  \draw[qGrid, line width=0.4pt, rounded corners=2pt, fill=qWin] (\x,\wy) rectangle (\x+3.8,2.10);
  \foreach \i in {0,...,4} { \qchip{\x+0.39+\i*0.62}{\cy+0.20}{0.145}{qCtl}{qInk} }
  \node at (\x+3.47,\cy+0.20) {$\cdots$};
  \node[anchor=south west] at (\x+0.08,\wy+0.02) {\textbf{\nm's controllers} \textperiodcentered{} Type 3 \textperiodcentered{} x4};
  \draw[wire] (\x+0.80,\wy) -- (\x+0.80,0.62);
  \draw[wire] (\x+3.0,\wy) -- (\x+3.0,0.62);
}
\foreach \x in {4.65,9.05,13.45} \draw[wire] (\x+1.9,2.10) -- (\x+1.9,2.95);

\foreach \i in {1,2,3} {
  \qchip{0.64+\i*0.62}{\cy+0.20}{0.145}{qPatch}{qInk}
  \draw[qBit, line width=0.6pt, fill=white] (0.575+\i*0.62,\cy+0.135) rectangle (0.705+\i*0.62,\cy+0.265);
}

\draw[qRootE!60, line width=0.5pt, rounded corners=2pt, fill=qQpu] (0.25,0.05) rectangle (17.25,0.62);
\node[ttl] at (8.95,0.33) {QPU \textperiodcentered{} analog drive and readout from each controller};
\qfridge{5.35}{0.35}

\draw[syn] (0.53,\cy+\ch+0.02) -- (0.53,2.93);
\draw[syn] (3.85,3.57) -- (3.85,4.13);
\node[small, text=qSyn, anchor=east, align=right] at (3.68,3.84) {\textbf{SYN} $\uparrow$ every round,\\from every controller};
\draw[bit] (5.25,4.13) -- (5.25,3.57);
\foreach \i in {1,2,3} \draw[bit] (0.64+\i*0.62,2.93) -- (0.64+\i*0.62,\cy+\ch+0.02);
\node[small, text=qBit, anchor=west, fill=white, inner sep=1pt] at (2.70,2.74) {\textbf{DEC} $\downarrow$ per logical measurement, only to the patch that branches (shaded)};
\draw[cfg] (15.35,4.13) -- (15.35,3.57);
\draw[cfg] (12.30,2.93) -- (12.30,2.12);
\node[small, text=qRootE, anchor=east, align=right] at (15.22,3.84) {\textbf{CFG} at rebinding,\\two rounds ahead};

\qstep{0.29}{2.20}{1}
\qstep{5.98}{4.30}{2}
\qstep{5.52}{3.84}{3}
\qstep{2.50}{2.52}{4}
\qstep{12.05}{2.30}{5}
\end{tikzpicture}
    \caption{\capsec{\projecttitle{} overview (\S\ref{sec:design-overview})}{All endpoints hang off one PBR switch; the host stays off the real-time path. \textbf{(1)}~Every round, each controller stores its syndrome into its decoder's landing bank, which \textbf{(2)}~latches it (deadline latch) and decodes. \textbf{(3)}~At a logical measurement, the decoder pushes the outcome into the DEC line of each controller of the patch that branches. \textbf{(4)}~At the feed-forward point, those controllers check the tag and vote over the trigger tree (branch barrier). \textbf{(5)}~The root rebinds windows with CFG records, two rounds ahead (epoch switch).}}
    \label{fig:design-overview}
\end{figure*}

\subsection{Scheduled Multicast}
\label{sec:req-fanout}

\myparagraph{The return path has the opposite shape}
The return path is sparse, set by the program, and addressed to sets that change, while the forward path is a dense, constant incast.
A patch completes at most one logical measurement per $d$ rounds, so a machine of $N_L$ patches settles at most $N_L/d$ one-bit outcomes per round (Table~\ref{tab:req-decisions}).
The outcomes a program waits on are fewer still: counting the dependent non-Clifford gates of Grover and adder circuits at $18$--$30$ logical qubits, at one logical operation plus one round per dependent gate, gives $0.1$--$0.3$ feed-forward decisions per round machine-wide.

\begin{table}[t]
\centering
\caption{\capsec{Decision traffic (\S\ref{sec:req-fanout})}{Per round, for the machines of Table~\ref{tab:mot-controllers}: a patch spans $k$ controllers, so $N_L/d$ outcomes become $k N_L/d$ line writes; FF/rd counts the feed-forward decisions of the most demanding circuit at that size.}}
\label{tab:req-decisions}
\scriptsize
\setlength{\tabcolsep}{2.6pt}
\begin{tabular}{lcrrrrr}
\toprule
& $k$ at & & \multicolumn{3}{c}{Lines/round at $q$} & \\
\cmidrule(lr){4-6}
Scenario & $q{=}28/64/128$ & $N_L/d$ & $28$ & $64$ & $128$ & FF/rd \\
\midrule
10 LQ, $d{=}9$  & 6/3/2  & 1.1 & 6.7  & 3.3  & 2.2 & 0.2 \\
30 LQ, $d{=}9$  & 6/3/2  & 3.3 & 20.0 & 10.0 & 6.7 & 0.3 \\
10 LQ, $d{=}17$ & 21/10/5 & 0.6 & 12.4 & 5.9  & 2.9 & 0.1 \\
\bottomrule
\end{tabular}
\end{table}

\begin{figure}[t]
    \centering
    \includegraphics[width=\columnwidth]{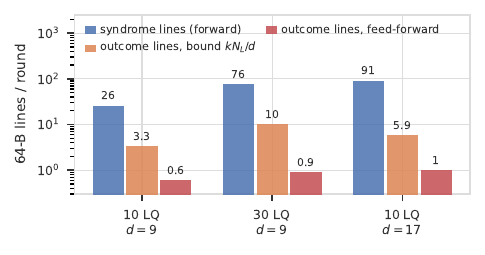}
    \caption{\capsec{Traffic on the two planes (\S\ref{sec:req-fanout})}{$64$-B lines per round for the machines of Table~\ref{tab:req-decisions} at $q{=}64$.}}
    \label{fig:req-planes}
\end{figure}

\myparagraph{Decision volume and addressing}
Each outcome is multicast to the $k$ controllers of its patch, so the return path carries at most $k N_L/d$ line writes per round, $3$--$10$ at $q{=}64$, and about one at the feed-forward points of real circuits, against $26$--$91$ syndrome lines on the forward path (Figure~\ref{fig:req-planes}).
The forward path's cost is bounded by the \emph{endpoint count} and the return path's by the \emph{logical operation rate}, two quantities set by unrelated knobs.
The compiled schedule fixes each write's destination set ahead of time and redraws it at each merge, every $d$ rounds, so the fabric must look up the three to twenty-one recipients of each bit.
Delivering one write to an arbitrary set of endpoints at a few microseconds' notice falls to the fabric; a host would reintroduce the root-complex bottleneck of \S\ref{sec:bg-control} in the opposite direction.

\finding{4}[Dynamically addressed traffic]{Decision traffic is at most $3$--$10$ line writes per round, each addressed to all controllers of a patch, a set the program redraws every $d$ rounds.}

\requirement{4}[Scheduled multicast]{Multicast each R2 write to every controller of its patch, to sets the compiled schedule fixes in advance and redraws every logical operation.}

\subsection{Summary}
\label{sec:req-summary}

\begin{table}[t]
\centering
\caption{\capsec{Requirements and how \projecttitle{} meets them (\S\ref{sec:req-summary})}{Budgets for the near-term machines of Table~\ref{tab:mot-controllers}; what CXL~3.1 supplies (\S\ref{sec:motivation}) and what \projecttitle{} builds on top (\S\ref{sec:design}).}}
\label{tab:mot-requirements}
\scriptsize
\setlength{\tabcolsep}{3pt}
\begin{tabularx}{\columnwidth}{@{}l>{\raggedright\arraybackslash}p{1.75cm}>{\raggedright\arraybackslash}X>{\raggedright\arraybackslash}X@{}}
\toprule
& \textbf{Requirement} & \textbf{CXL 3.1 supplies} & \textbf{\projecttitle{} adds} \\
\midrule
R1 & \textbf{Tail-bounded latency}, $0.65$--$1.6$\,\textmu s & Load/store in $170$--$400$\,ns, no doorbells or interrupts~\cite{gholkar2026vistara} & \textit{Deadline latch}\newline on a direct decision push \\
\addlinespace[2pt]
R2 & \textbf{Decision delivery}, $1$ write/copy & Addressed, line-atomic $64$-B writes into device memory, peer to peer & \textit{Line records}\newline with tag and epoch \\
\addlinespace[2pt]
R3 & \textbf{Synchronized incast}, ${\leq}\,5$ decoders & PBR: up to $4{,}096$ endpoints in non-tree topologies~\cite{an2026xerxes, panmnesia2026cxlswitch} & \textit{Epoch switch}\newline with a shadow window \\
\addlinespace[2pt]
R4 & \textbf{Scheduled multicast}, ${\leq}\,20$ lines/round & Stores to any address, with no per-destination setup & \textit{Branch barrier}\newline over $k$ pushed stores \\
\bottomrule
\end{tabularx}
\end{table}

The four requirements are coupled (Table~\ref{tab:mot-requirements}).
R1 sets the deadline that R2's writes must meet, R2 makes the return path the addressed multicast of R4, and denser controllers ease both R3 and R4 without removing the per-round incast or the feed-forward point.
Agreement among the copies of an outcome needs no consensus protocol, because the compiled circuit fixes which controllers participate and when.
Today's transports lack addressing and aggregation at this scale, as well as atomic, self-identifying writes; \S\ref{sec:motivation} argues that CXL~3.1 supplies the transport, and \S\ref{sec:design} builds the rest on top.

\section{Why CXL 3.1 and Why Now?}
\label{sec:motivation}
\label{sec:mot-why-cxl}

\myparagraph{Heterogeneity without a lingua franca}
The QEC control plane is multi-vendor by construction: control and readout FPGAs, FPGA and ASIC decoders, GPUs, and host CPUs each bring their own ISA and memory consistency model.
Point-to-point message passing sidesteps that heterogeneity by replicating shared state, such as syndrome history and decoder windows, and synchronizing it across devices inside the microsecond budget.
A common load/store fabric lets all devices address one memory instead, and the control plane requires little of it: a $64$-byte store must arrive whole, the guarantee that synthesized, formally verified CXL bridges establish across host protocols at ${\sim}5\%$ overhead~\cite{lefort2026c3, lefort2026vcxlgen}.

\myparagraph{Mapping the requirements}
Plain loads and stores over port-based routing cover the transport half of each requirement of \S\ref{sec:requirements} (Table~\ref{tab:mot-requirements}).
They leave the semantics of R2 and rebinding at the pace of R3 to the control plane, since the fabric manager rebinds in a hundred milliseconds or more (\S\ref{sec:bg-cxl}).
NVQLink, the one link built for this loop, adds a hard-wired topology to its $2.9$\,\textmu s round trip and so misses R3 and R4 as well as R1~\cite{nvidia2026cudaqrealtime, nvidia2025nvqlink}.
The hardware has also reached silicon: CXL ASICs with DRAM-like tails~\cite{gholkar2026vistara} and PBR switches~\cite{panmnesia2026cxlswitch}.

\myparagraph{The GPU question}
The real-time path belongs to FPGAs and ASICs: they hold sub-microsecond decoding (Table~\ref{tab:req-decoders}) and ship with CXL endpoint IP today~\cite{panmnesia2026cxlswitch}, while a GPU pipeline takes ${\sim}2.1$\,\textmu s before any transport~\cite{nvidia2026cudaqqec} and shipping NVIDIA GPUs attach over NVLink.
GPUs fit throughput-bound work instead, such as batch re-decoding and calibration, through a host attached to both the fabric and the GPUs.
\projecttitle{} therefore keeps GPUs off the real-time path, as optional batch decoders behind that host.

\takeaway[Transport from CXL, semantics on top]{CXL~3.1 supplies the transport half of every requirement in shipping silicon: addressed, line-atomic, peer-to-peer stores across thousands of endpoints. \S\ref{sec:design} adds decision semantics and surgery-pace rebinding.}

\section{\projecttitle{} Design}
\label{sec:design}

\projecttitle{} maps the QEC loop of \S\ref{sec:background} onto one CXL~3.1 fabric, so that each of the loop's three events, the round, the logical measurement, and the surgery step, becomes a fixed pattern of plain stores (Figure~\ref{fig:design-overview}).
The fabric supplies addressed, line-atomic transport; on top of it \projecttitle{} adds four mechanisms, each answering a hazard of the loop identified in \S\ref{sec:requirements}: \emph{line records} that let a controller tell the current outcome from the previous one (\S\ref{sec:design-additions}), a \emph{deadline latch} that starts each round's decode on time and a \emph{branch barrier} that makes a patch branch as one (\S\ref{sec:design-protocol}), and an \emph{epoch switch} that redraws decoding windows at surgery pace (\S\ref{sec:design-elasticity}).

\subsection{Overview}
\label{sec:design-overview}
\label{sec:design-planes}

\projecttitle{} starts from the QEC loop and its timing, and derives the fabric and its memory rules from them.

\myparagraph{The QEC loop as data flows}
Since each event of the loop has a fixed schedule and producers and consumers that the compiled program knows in advance, \projecttitle{} turns it into a pre-addressed set of stores.
\emph{Every round}, each controller stores one syndrome record to the decoder that owns its patch's decoding window, an incast that must close within the round (R1, R3).
\emph{At every logical measurement}, the decoder stores the outcome bit into each of the patch's $k$ controllers, which apply it at the scheduled feed-forward point (R2, R4); the Pauli frame stays inside the decoder, so the round itself returns nothing to the controllers.
\emph{At each surgery step}, every ${\sim}d$ rounds, the program redraws the decoding windows and outcome sets, and with them all destinations (R3, R4).

\myparagraph{Fabric topology}
The loop needs each controller to reach its decoder, and each decoder to reach any controller a surgery step may add to its patch, in one traversal with no host or software on this \emph{real-time path} (R1, R3); \projecttitle{} therefore makes all real-time endpoints peers on one port-based-routing switch, which forwards each store by its destination address in a single hop~\cite{cxl31_spec, panmnesia2026cxlswitch}.
Besides the controllers and decoders, the switch connects the \emph{root}, an FPGA that holds the compiled program and issues configuration records; the root stays off the decision path, because each decoder stores its outcome directly into the controllers that branch on it.
Controllers, decoders, and the root are Type~3 devices~\cite[\S3.3.2.1, \S7.7.10]{cxl31_spec} on x4 and x8 ports: each issues \texttt{CXL.mem} stores to its peers and exposes a small region of device-attached memory that its peers store into, so a syndrome lands in its decoder's memory and a decision in its controller's.
The host enumerates the fabric and loads all tables through a hierarchy-routed edge port, then stays off the real-time path.
CXL carries no clock, so timing travels on a separate trigger tree: the reference clock, the round tick, and the patch-wide go/no-go vote of \S\ref{sec:design-protocol}.

\myparagraph{Scaling out}
One $256$-lane switch carries $48$ controllers at x4, four decoders and the root at x8, and the host at x8, $240$ lanes, or $248$ with the optional fabric-attached memory (\S\ref{sec:design-elasticity}); at $q{=}64$ that covers the smaller near-term machines of Table~\ref{tab:mot-controllers}.
Larger machines add leaf switches under a spine, with one rule: a decoder and all controllers in its window share a leaf, so the real-time path stays one hop and the spine carries only cross-leaf surgery, rebinding, and history.
Each extra switch adds $85$\,ns, and PBR addresses up to $4{,}096$ endpoints~\cite{cxl31_spec}.

\myparagraph{Memory-access invariants}
To avoid collisions on the real-time path, \projecttitle{} makes each access a single posted store into a line with one writer and one known reader; four invariants deliver that.
\emph{One writer per line}: each line has one writer per epoch, checked when the host loads the tables, so no coherency agent has a sharer to track (R2).
\emph{No remote loads on the real-time path}: agents read only their own on-chip memory; thus, the fabric sees only stores and each traversal is one-way (R1).
\emph{Banks by round parity}: anything written once per round has two slots, and round $r$ lands in bank $r \bmod 2$ while the reader works on the other, so no write lands in a line being read and no writer waits for a completion (R1, R3).
\emph{Switch tables, never rewrite them}: the host writes tables only while the machine is idle, and at run time a configuration record names a pre-loaded table and the round at which it takes effect (R3).

\subsection{Records}
\label{sec:design-additions}
\label{sec:design-layout}

Each syndrome and outcome travels as one self-describing line, from which a reader learns the round or logical measurement it belongs to.

\begin{figure}[t]
    \centering
    \definecolor{qInk}{HTML}{2B2B2B}
\definecolor{qMuted}{HTML}{6E6E6E}
\definecolor{rHead}{HTML}{D6DEEC}
\definecolor{rCrc}{HTML}{CFCFCF}
\definecolor{rSyn}{HTML}{C9D8F2}
\definecolor{rDec}{HTML}{F8D9C1}
\definecolor{rCfg}{HTML}{E2D8F2}
\begin{tikzpicture}[x=1cm, y=1cm, line cap=round,
    every node/.style={font=\sffamily\fontsize{6.4}{7.6}\selectfont, text=qInk},
    lab/.style={font=\sffamily\bfseries\fontsize{7}{8.2}\selectfont, anchor=east},
    fld/.style={draw=qInk, line width=0.4pt}]
\def\B{0.112}
\def\x0{1.15}
\def\h{0.40}
\newcommand{\fld}[5]{%
  \draw[fld, fill=#4] ({\x0+#2*\B},#1) rectangle ({\x0+#3*\B},#1+\h);
  \node at ({\x0+(#2+#3)/2*\B},#1+\h/2) {#5};}
\newcommand{\rsv}[3]{%
  \draw[fld, pattern=north east lines, pattern color=qMuted!60] ({\x0+#2*\B},#1) rectangle ({\x0+#3*\B},#1+\h);
  \node[fill=white, inner sep=0.6pt] at ({\x0+(#2+#3)/2*\B},#1+\h/2) {reserved};}

\def\y{2.78}\def\Bh{0.62}
\node[lab] at (\x0-0.08,\y+\h/2) {head};
\foreach \a/\b/\t in {0/4/{tag: round or sequence no.}, 4/5/type, 5/7/{source port}, 7/8/epoch} {
  \draw[fld, fill=rHead] ({\x0+\a*\Bh},\y) rectangle ({\x0+\b*\Bh},\y+\h);
  \node at ({\x0+(\a+\b)/2*\Bh},\y+\h/2) {\t};
}
\draw[fld, fill=white, dash pattern=on 1.5pt off 1pt] ({\x0+8*\Bh},\y) rectangle ({\x0+64*\B-4*\B},\y+\h);
\node[text=qMuted] at ({(\x0+8*\Bh+\x0+60*\B)/2},\y+\h/2) {body};
\fld{\y}{60}{64}{rCrc}{CRC}
\foreach \b in {0,4,5,7,8} \node[anchor=south, text=qMuted, inner sep=1pt] at ({\x0+\b*\Bh},\y+\h) {\b};

\foreach \b in {0,8,16,32,48,60,64}
  \node[anchor=south, text=qMuted, inner sep=1pt] at ({\x0+\b*\B},2.26) {\b};
\draw[qMuted, line width=0.3pt] (\x0,2.26) -- ({\x0+64*\B},2.26);

\def\y{1.82}
\node[lab, text=rSyn!45!black] at (\x0-0.08,\y+\h/2) {SYN};
\fld{\y}{0}{8}{rHead}{head}
\fld{\y}{8}{16}{rSyn}{hard bits}
\fld{\y}{16}{52}{rSyn}{18 soft values $\times$ 16 b}
\fld{\y}{52}{60}{rSyn}{time}
\fld{\y}{60}{64}{rCrc}{CRC}

\def\y{1.36}
\node[lab, text=rSyn!45!black] at (\x0-0.08,\y+\h/2) {SYN$_{1..3}$};
\fld{\y}{0}{8}{rHead}{head}
\fld{\y}{8}{60}{rSyn}{26 soft values $\times$ 16 b}
\fld{\y}{60}{64}{rCrc}{CRC}

\def\y{0.90}
\node[lab, text=rDec!40!black] at (\x0-0.08,\y+\h/2) {DEC};
\fld{\y}{0}{8}{rHead}{head}
\fld{\y}{8}{12}{rDec}{rnd}
\fld{\y}{12}{20}{rDec}{outcome}
\rsv{\y}{20}{60}
\fld{\y}{60}{64}{rCrc}{CRC}

\def\y{0.44}
\node[lab, text=rCfg!40!black] at (\x0-0.08,\y+\h/2) {CFG};
\fld{\y}{0}{8}{rHead}{head}
\fld{\y}{8}{12}{rCfg}{cfg}
\fld{\y}{12}{16}{rCfg}{rnd}
\fld{\y}{16}{49}{rCfg}{up to four destinations, mask}
\rsv{\y}{49}{60}
\fld{\y}{60}{64}{rCrc}{CRC}
\end{tikzpicture}
    \caption{\capsec{Records (\S\ref{sec:design-additions})}{One $64$-B line each, drawn to scale, with a shared head (enlarged above) and a CRC tail.}}
    \label{fig:design-records}
\end{figure}
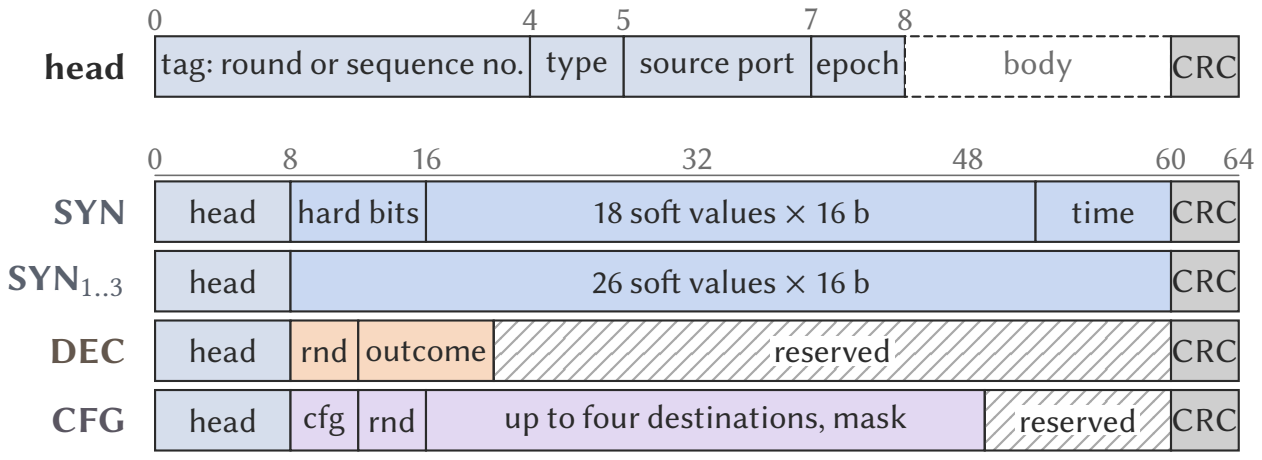

\myparagraph{Record format}
Since \texttt{CXL.mem} moves and commits data in $64$-byte lines, each real-time message is one \emph{line record} that fills exactly one line, which the target commits whole and the reader sees whole (R2).
All records share an $8$-byte head and a $4$-byte tail (Figure~\ref{fig:design-records}): a $32$-bit tag, the record type and flags, the writer's $12$-bit port ID, and an ownership epoch, followed by a body of up to $52$ bytes and a CRC-32 over the rest.
A record lands in a \emph{slot}, a line of its writer alone (\S\ref{sec:design-overview}), so a store never rewrites a neighbour's record.

\myparagraph{Record types}
Each real-time flow has its own record type, so a reader decodes a line from its head alone.
A \emph{SYN} record carries one controller's syndrome for one round: up to $64$ hard bits, $18$ soft readout values, and a timestamp for diagnostics; a controller whose soft readout does not fit sends a group of up to four records, which the head numbers.
A \emph{DEC} record carries a decision: the outcome bits of one logical measurement and the round in which it completed, stored into the controllers that branch on it.
A \emph{CFG} record carries a reconfiguration from the root: the ID of a pre-loaded table, the round at which it takes effect, and up to four destination addresses.

\myparagraph{In-line versioning and integrity}
\texttt{CXL.mem} orders nothing across lines and announces no events; therefore, everything a reader needs to judge a record travels inside it.
The tag versions the record: a SYN's tag is its round and a DEC's is the sequence number the compiled program gave its logical measurement, so one atomic store publishes the value and its version together~\cite{dragojevic2014farm}, and the reader compares the tag against the round or branch it expects.
The epoch marks the ownership in force when the record was written; after a rebinding, a late record from the previous owner is thus recognized and dropped.
The CRC protects the record end to end: the switch checks and regenerates the link CRC at each hop, so only a CRC inside the record covers the switch's buffers and catches misdelivered records.

\subsection{The Control-Loop Protocol}
\label{sec:design-protocol}

The protocol follows the two timescales of the loop: a syndrome incast every round, and a decision push at each logical measurement that a feed-forward point waits on.

{
 \newcommand{\myfontsizealgorithms}{\fontsize{8}{8}\selectfont}
 \LinesNumbered
 \setlength{\parskip}{0pt}
 \begin{algorithm}[t]
     \myfontsizealgorithms
     \SetAlgoLined
     \DontPrintSemicolon
     \newcommand\mycommfont[1]{\fontsize{8}{8}\textcolor{codegreen}{#1}}
     \SetCommentSty{mycommfont}
     \SetNoFillComment
     \SetAlgoNoEnd
     \underline{{\bf tick}(round: $r$)} \\
     \tcc{Epoch switch, at every endpoint}
     \lIf{$\mathit{CFG}.\mathit{round} = r$}{$\mathit{active}, \mathit{epoch} \gets \mathit{CFG}$}
     \tcc{Controller: syndrome incast}
     \ForEach(\tcp*[f]{two in a hand-over}){decoder $D \in \mathit{active}.\mathit{dst}$}{
         \textbf{store} $\mathit{SYN}\{r, \mathit{epoch}\} \rightarrow D.\mathit{bank}[r \bmod 2] + \mathit{active}.\mathit{slot}$
     }
     \tcc{Decoder: deadline latch, decode, decision push}
     wait until all expected slots are valid \textbf{or} the deadline

     $\mathit{out} \gets \text{Decode}(\text{Latch}(\mathit{bank}[r \bmod 2]))$ \tcp*{gaps are erasures}

     \ForEach{measurement $b$ done at $r$, $I \in \mathit{active}.\mathit{patch}(b)$}{
         \textbf{store} $\mathit{DEC}\{b, \mathit{epoch}, \mathit{out}[b]\} \rightarrow I.\mathit{DEC}[b \bmod 2]$
     }
     \tcc{Controller: branch barrier}
     \If{a branch $b$ is due at $r$}{
         $L \gets \mathit{DEC}[b \bmod 2]$

         \text{Vote}(\text{Valid}($L$, $b$)) \tcp*{tag, epoch, CRC}

         \lIf{the patch voted ready}{\text{TakeBranch}($L.\mathit{outcome}$)}
         \lElse{run one more round}
     }
     \caption{\capsec{One round of the protocol (\S\ref{sec:design-protocol}, \S\ref{sec:design-elasticity})}{Every real-time access is a posted store or a local read.}}
    \label{alg:round}
 \end{algorithm}
}

\myparagraph{Syndrome incast, every round}
A decoder can start only once its round is complete, and one straggling controller must not hold the whole window back (R1, R3). Therefore, the incast is landed in place and closed by a \emph{deadline latch}.
After readout, each controller stores its SYN records into its decoder's landing bank for that round's parity, at an address it computes from its destination table and the round; the store is posted and the controller moves on.
At the decoder's port, a comparator checks each landing record's tag against the round the bank expects and marks its slot valid, while a record from any other round is counted and ignored.
The decoder latches the bank when all expected slots are valid or the slot deadline expires, whichever is first (Algorithm~\ref{alg:round}, lines~5--6); a source missing at the deadline is decoded as an \emph{erasure}, a known gap in the syndrome, so the round latches on time and only that source's checks lose information.

\myparagraph{Decision delivery, per logical measurement}
The bit must reach all controllers of the patch in one traversal, because a second hop would come straight out of R1's budget (R2, R4).
When a logical measurement completes, the decoder therefore performs a \emph{direct decision push}: it stores a DEC record directly into each of the patch's $k$ controllers, $k$ posted full-line writes issued back to back, with no root and no host on the path; these $k$ unicast stores, to addresses from the decoder's table, replace the multicast that \texttt{CXL.mem} lacks.
Each controller holds two DEC lines, alternating by the parity of the measurement's sequence number, so a new decision never lands in the line a branch may be reading.
Each store's completion returns to the decoder as a receipt, which it logs but never waits on.

\myparagraph{Branch barrier}
The controllers of a patch must take the same branch at the same moment, and none of them can see the others' lines. Thus, agreement is reached by a \emph{branch barrier}: a check of what each one holds locally plus one bit of coordination over the trigger tree that already synchronizes them (\S\ref{sec:bg-control}, Figure~\ref{fig:req-late-copy}c).
At the feed-forward point, each controller checks its current DEC line (Algorithm~\ref{alg:round}, lines~9--13): the tag must equal the branch's sequence number, the epoch the one in force, and the CRC must hold.
It then reports \emph{ready} or \emph{miss} on the patch's trigger tree, and the controllers of the patch apply the outcome only if all of them reported ready.
The hub of the trigger tree ORs the miss lines of the patch's controllers, using a mask from the compiled schedule that switches with the epoch, and broadcasts the result to all of them in one fixed-latency hop.

\myparagraph{Late-decision recovery}
To keep a late decision from causing a wrong branch, a miss at any controller stops the whole patch for exactly one round.
On a failed vote, all controllers of the patch run one more round of error correction and repeat the check at the next round; the late DEC record still lands in its line and is picked up then.
The remaining hazards are excluded by construction: a line commits whole, so no read is torn, a stale record fails the tag check, and a record from a former owner fails the epoch check.

\subsection{Rebinding at Surgery Pace}
\label{sec:design-elasticity}

Surgery redraws decoding windows and the controller sets that share an outcome; \projecttitle{} moves both between rounds.

\begin{figure}[t]
    \centering
    \definecolor{qInk}{HTML}{2B2B2B}
\definecolor{qMuted}{HTML}{6E6E6E}
\definecolor{qSyn}{HTML}{3A64B0}
\definecolor{qBit}{HTML}{D9732E}
\definecolor{qDecF}{HTML}{D3ECE6}\definecolor{qDecE}{HTML}{1F7A6C}
\definecolor{qCtl}{HTML}{E4E9F1}
\definecolor{qBad}{HTML}{C0392B}
\providecommand{\qstep}[3]{%
  \node[circle, fill=qInk, text=white, inner sep=0.6pt, minimum size=8.5pt, draw=white, line width=0.8pt,
        font=\sffamily\bfseries\fontsize{5.6}{6}\selectfont] at (#1,#2) {#3};}
\begin{tikzpicture}[x=1cm, y=1cm, line cap=round,
    every node/.style={font=\sffamily\fontsize{6.2}{7.2}\selectfont, text=qInk},
    lane/.style={font=\sffamily\bfseries\fontsize{6.4}{7.4}\selectfont, anchor=east, align=right},
    cfg/.style={qInk, line width=0.6pt, dash pattern=on 1.6pt off 1.1pt, -{Stealth[length=3pt]}},
    bit/.style={qBit, line width=0.9pt, -{Stealth[length=3.2pt]}}]
\node[lane] at (1.2,2.71) {root};
\node[lane] at (1.2,1.97) {window's\\controllers};
\node[lane, text=qDecE] at (1.2,1.25) {old\\decoder $D_0$};
\node[lane, text=qDecE] at (1.2,0.53) {new\\decoder $D_1$};
\begin{scope}[xshift=6.05cm, x=0.4cm]
  \draw[qMuted!50, line width=0.4pt] (-12,2.71) -- (3,2.71);

  \fill[qCtl] (-12,1.82) rectangle (-9,2.12);
  \fill[qSyn!22] (-9,1.82) rectangle (0,2.12);
  \fill[qSyn!40] (0,1.82) rectangle (3,2.12);
  \node at (-10.5,1.97) {$\to D_0$};
  \node at (-4.5,1.97) {SYN $\to D_0$ and $D_1$};
  \node at (1.5,1.97) {$\to D_1$};
  \node[anchor=south, text=qMuted, inner sep=1pt] at (-5,2.13) {epoch $e$};
  \node[anchor=south, text=qMuted, inner sep=1pt] at (1.6,2.13) {epoch $e{+}1$};

  \fill[qDecF] (-12,1.10) rectangle (0,1.40);
  \node at (-6,1.25) {decodes the window};

  \draw[qDecE!60, line width=0.3pt, pattern=north east lines, pattern color=qDecE!45] (-9,0.38) rectangle (0,0.68);
  \node[fill=white, inner sep=0.8pt] at (-4.5,0.53) {builds $d$ rounds of history};
  \fill[qDecF] (0,0.38) rectangle (3,0.68);
  \node at (1.5,0.53) {decodes};

  \fill[qInk] (-11.18,2.62) rectangle (-10.82,2.80);
  \draw[cfg] (-11,2.62) -- (-9,2.12);
  \qstep{-11}{2.98}{1}
  \node[anchor=west, inner sep=1pt] at (-10.55,2.98) {CFG: add $D_1$};
  \fill[qInk] (-2.18,2.62) rectangle (-1.82,2.80);
  \draw[cfg] (-2,2.62) -- (0,2.12);
  \qstep{-2}{2.98}{2}
  \node[anchor=west, inner sep=1pt] at (-1.55,2.98) {CFG: switch at $k$};

  \draw[qInk, line width=0.6pt, dash pattern=on 2.2pt off 1.6pt] (0,0.12) -- (0,2.40);
  \qstep{0}{0.89}{3}

  \draw[bit] (-0.4,1.40) -- (1.5,1.76);
  \node[text=qBad, font=\sffamily\bfseries\fontsize{8}{8}\selectfont] at (1.75,1.77) {$\times$};
  \node[anchor=north west, align=left, text=qBad, inner sep=1pt] at (0.45,1.38) {late DEC\\(epoch $e$)\\rejected};

  \draw[qMuted, line width=0.4pt] (-12,0.0) -- (3,0.0);
  \foreach \r/\l in {-11/$k{-}d{-}2$, -9/$k{-}d$, -2/$k{-}2$, 0/$k$} {
    \draw[qMuted, line width=0.4pt] (\r,0.0) -- (\r,-0.05);
    \node[anchor=north, text=qMuted, inner sep=1pt] at (\r,-0.05) {\l};
  }
  \node[anchor=north east, text=qMuted, inner sep=1pt] at (3,-0.05) {rounds};
\end{scope}
\end{tikzpicture}
    \caption{\capsec{Epoch switch (\S\ref{sec:design-elasticity})}{A window moves from decoder $D_0$ to $D_1$ at round $k$, with $d{=}9$ drawn to scale. \textbf{(1)}~A CFG record adds $D_1$ as a second destination, so it builds the window's history from the live stream. \textbf{(2)}~A CFG record names the switch round two rounds ahead. \textbf{(3)}~At $k$, all endpoints flip to the pre-loaded table and advance their epoch, so a late record from $D_0$ fails the epoch check.}}
    \label{fig:design-epoch}
\end{figure}
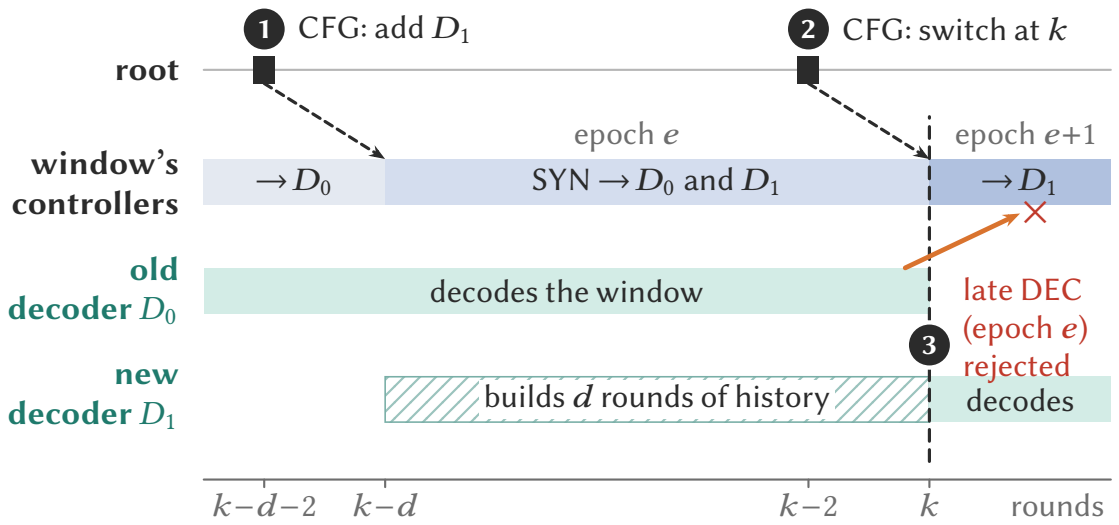

\myparagraph{Table-driven rebinding}
Because binding or unbinding a port through the fabric manager is a hot-plug operation of at least $100$\,ms (\S\ref{sec:bg-cxl}) and a surgery step lasts a few microseconds, \projecttitle{} makes rebinding a data operation, the \emph{epoch switch}, and runs no fabric-manager operation while a program executes.
All destinations an endpoint stores to come from a table the host loads before the run: a controller's table names its decoder and slot, and a decoder's names the DEC lines of each patch it serves; each table holds several pre-loaded configurations.
To rebind, the root stores a CFG record two rounds ahead naming the configuration and the round at which it takes effect; at that round affected endpoints switch tables in one register flip and increment their epoch (Algorithm~\ref{alg:round}, line~2), so records in flight from the previous owner fail the epoch check (\S\ref{sec:design-additions}, Figure~\ref{fig:design-epoch}).

\myparagraph{Decoder hand-over}
A decoder that takes over a window needs that window's last $d$ rounds of syndromes before it can decode correctly, and loading them at the switch would put a bulk transfer on the real-time path.
The root therefore opens a \emph{shadow window}: it adds the new decoder as a second destination for the window's controllers $d$ rounds before the switch, and the decoder builds its history from the live stream and takes over with a full window; a controller's table holds up to four destinations for this purpose.
When the schedule announces a switch less than $d$ rounds ahead, a \emph{cold switch} takes its place: the new decoder reads the window's history from fabric-attached memory at the switch round and starts after a short stall (\S\ref{sec:eval-rebind}).
For brief merges, \emph{fusion} is the alternative: both decoders keep their windows and exchange boundary records across the seam every merge round over the same store path.

\myparagraph{Off-path history}
Throughput-bound consumers such as GPU re-decoding, calibration, and logging need syndrome history, and so do recovery from a decoder crash and a cold switch.
Each round a decoder stores one history line per patch into optional fabric-attached Type~3 memory, which only a cold switch reads at run time.

\section{Implementation}
\label{sec:implementation}

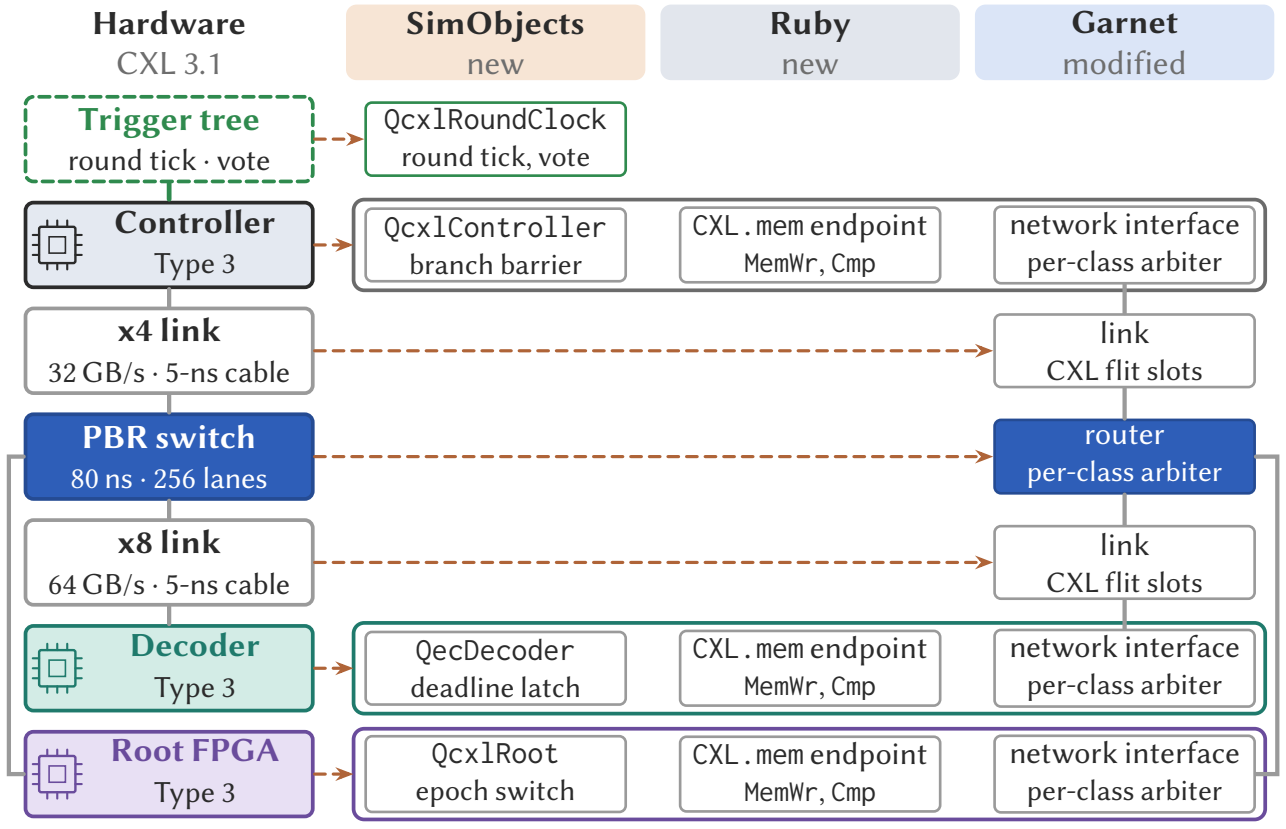
\begin{figure}[t]
    \centering
    \definecolor{qInk}{HTML}{2B2B2B}
\definecolor{qMuted}{HTML}{6E6E6E}
\definecolor{qGrid}{HTML}{9A9A9A}
\definecolor{qSwF}{HTML}{2E5EB8}
\definecolor{qDecF}{HTML}{D3ECE6}\definecolor{qDecE}{HTML}{1F7A6C}
\definecolor{qRootF}{HTML}{E8E0F4}\definecolor{qRootE}{HTML}{6A4C9C}
\definecolor{qCtl}{HTML}{E4E9F1}
\definecolor{qOk}{HTML}{2F8A4E}
\definecolor{qCppB}{HTML}{F7E5D5}\definecolor{qRubyB}{HTML}{E2E6ED}\definecolor{qGarB}{HTML}{DBE5F7}\definecolor{qArrow}{HTML}{AF6438}
\providecommand{\qchip}[5]{%
  \draw[#5, line width=0.45pt, fill=#4, rounded corners=0.4pt] ({#1-#3},{#2-#3}) rectangle ({#1+#3},{#2+#3});
  \foreach \t in {-0.55,0,0.55} {
    \draw[#5, line width=0.4pt] ({#1+\t*#3},{#2+#3}) -- ({#1+\t*#3},{#2+1.35*#3});
    \draw[#5, line width=0.4pt] ({#1+\t*#3},{#2-#3}) -- ({#1+\t*#3},{#2-1.35*#3});
    \draw[#5, line width=0.4pt] ({#1-#3},{#2+\t*#3}) -- ({#1-1.35*#3},{#2+\t*#3});
    \draw[#5, line width=0.4pt] ({#1+#3},{#2+\t*#3}) -- ({#1+1.35*#3},{#2+\t*#3});
  }
  \draw[#5, line width=0.3pt] ({#1-0.45*#3},{#2-0.45*#3}) rectangle ({#1+0.45*#3},{#2+0.45*#3});}
\begin{tikzpicture}[x=1cm, y=1cm, line cap=round,
    every node/.style={font=\sffamily\fontsize{6.4}{7.6}\selectfont, text=qInk},
    hw/.style={rounded corners=1.5pt, line width=0.7pt, align=center, inner sep=1pt, minimum width=1.90cm, minimum height=0.56cm},
    part/.style={draw=qGrid, line width=0.5pt, rounded corners=1.2pt, fill=white, align=center, inner sep=1pt,
                 minimum height=0.48cm, font=\sffamily\fontsize{6.0}{7.0}\selectfont},
    wire/.style={qGrid, line width=0.8pt},
    right/.style={qArrow, line width=0.6pt, dash pattern=on 2pt off 1.5pt, -{Stealth[length=3.4pt]}}]
\def\qs{\fontsize{5.8}{6.8}\selectfont}\def\qp{\fontsize{5.6}{6.6}\selectfont}
\def\xH{1.11}\def\xC{3.27}\def\xR{5.35}\def\xG{7.43}
\def\yT{-0.62}\def\yA{-1.32}\def\yB{-2.02}\def\yS{-2.72}\def\yD{-3.42}\def\yE{-4.12}\def\yF{-4.82}

\node[align=center] at (\xH,0.02) {\textbf{Hardware}\\\textcolor{qMuted}{CXL 3.1}};
\foreach \x/\c/\t/\st in {\xC/qCppB/SimObjects/new, \xR/qRubyB/Ruby/new, \xG/qGarB/Garnet/modified}
  \node[fill=\c, rounded corners=2pt, minimum width=1.98cm, minimum height=0.50cm, align=center, inner sep=1pt]
    at (\x,0.02) {\textbf{\t}\\\textcolor{qMuted}{\st}};

\node[hw, draw=qOk, dash pattern=on 2pt off 1.2pt, fill=white] (hT) at (\xH,\yT)
  {\textbf{\textcolor{qOk}{Trigger tree}}\\{\qs round tick \textperiodcentered{} vote}};
\node[hw, draw=qInk, fill=qCtl] (hA) at (\xH,\yA) {};
\qchip{\xH-0.74}{\yA}{0.12}{qCtl}{qInk}
\node[align=center] at (\xH+0.17,\yA) {\textbf{Controller}\\{\qs Type 3}};
\node[hw, draw=qGrid, fill=white] (hB) at (\xH,\yB) {\textbf{x4 link}\\{\qs $32$\,GB/s \textperiodcentered{} $5$-ns cable}};
\node[hw, draw=qSwF!80!black, fill=qSwF] (hS) at (\xH,\yS)
  {\textbf{\textcolor{white}{PBR switch}}\\{\qs\textcolor{white}{$80$\,ns \textperiodcentered{} $256$ lanes}}};
\node[hw, draw=qGrid, fill=white] (hD) at (\xH,\yD) {\textbf{x8 link}\\{\qs $64$\,GB/s \textperiodcentered{} $5$-ns cable}};
\node[hw, draw=qDecE, fill=qDecF] (hE) at (\xH,\yE) {};
\qchip{\xH-0.74}{\yE}{0.12}{qDecF}{qDecE}
\node[align=center] at (\xH+0.17,\yE) {\textbf{\textcolor{qDecE}{Decoder}}\\{\qs Type 3}};
\node[hw, draw=qRootE, fill=qRootF] (hF) at (\xH,\yF) {};
\qchip{\xH-0.74}{\yF}{0.12}{qRootF}{qRootE}
\node[align=center] at (\xH+0.17,\yF) {\textbf{\textcolor{qRootE}{Root FPGA}}\\{\qs Type 3}};
\draw[wire] (hA) -- (hB) -- (hS) -- (hD) -- (hE);
\draw[wire] (hS.west) -- (0.05,\yS) -- (0.05,\yF) -- (hF.west);
\draw[qOk, line width=0.9pt, dash pattern=on 3pt off 1.5pt] (hT) -- (hA);

\node[part, minimum width=1.72cm, draw=qOk] (cT) at (\xC,\yT) {\texttt{QcxlRoundClock}\\{\qp round tick, vote}};
\node[part, minimum width=1.72cm] (cA) at (\xC,\yA) {\texttt{QcxlController}\\{\qp branch barrier}};
\node[part, minimum width=1.72cm] (cE) at (\xC,\yE) {\texttt{QecDecoder}\\{\qp deadline latch}};
\node[part, minimum width=1.72cm] (cF) at (\xC,\yF) {\texttt{QcxlRoot}\\{\qp epoch switch}};
\draw[right] (hT.east) -- (cT.west);
\foreach \y/\h/\e in {\yA/hA/qInk!70, \yE/hE/qDecE, \yF/hF/qRootE} {
  \draw[draw=\e, line width=0.7pt, rounded corners=2pt] (2.33,\y-0.30) rectangle (8.36,\y+0.30);
  \draw[right] (\h.east) -- (2.33,\y);
}

\foreach \y in {\yA,\yE,\yF}
  \node[part, minimum width=1.72cm] at (\xR,\y) {\texttt{CXL.mem} endpoint\\{\qp \texttt{MemWr}, \texttt{Cmp}}};

\node[part, minimum width=1.72cm] (nA) at (\xG,\yA) {network interface\\{\qp per-class arbiter}};
\node[part, minimum width=1.72cm] (lB) at (\xG,\yB) {link\\{\qp CXL flit slots}};
\node[part, minimum width=1.72cm, fill=qSwF, draw=qSwF!80!black] (rS) at (\xG,\yS)
  {\textcolor{white}{router}\\{\qp\textcolor{white}{per-class arbiter}}};
\node[part, minimum width=1.72cm] (lD) at (\xG,\yD) {link\\{\qp CXL flit slots}};
\node[part, minimum width=1.72cm] (nE) at (\xG,\yE) {network interface\\{\qp per-class arbiter}};
\node[part, minimum width=1.72cm] (nF) at (\xG,\yF) {network interface\\{\qp per-class arbiter}};
\draw[wire] (nA) -- (lB) -- (rS) -- (lD) -- (nE);
\draw[wire] (rS.east) -- (8.44,\yS) -- (8.44,\yF) -- (nF.east);
\draw[right] (hB.east) -- (lB.west);
\draw[right] (hS.east) -- (rS.west);
\draw[right] (hD.east) -- (lD.west);
\end{tikzpicture}
    \caption{\capsec{Implementation in gem5 (\S\ref{sec:implementation})}{Left: Figure~\ref{fig:design-overview}'s machine; right: the gem5 model of each element and our changes.}}
    \label{fig:impl-stack}
\end{figure}

We implement \projecttitle{} in gem5 v25.1.0.1~\cite{lowepower2020gem5}, so the controllers, decoders, and root of Figure~\ref{fig:design-overview} exchange records over a simulated CXL~3.1 fabric (Figure~\ref{fig:impl-stack}).
We change gem5 in three places: new C++ SimObjects hold each role's logic, a new Ruby protocol in SLICC is each role's \texttt{CXL.mem} endpoint, and modified Garnet network interfaces, links, and routers~\cite{agarwal2009garnet, bharadwaj2020kite} act as CXL links and switches.

\begin{figure*}[t]
    \centering
    \includegraphics[width=\textwidth]{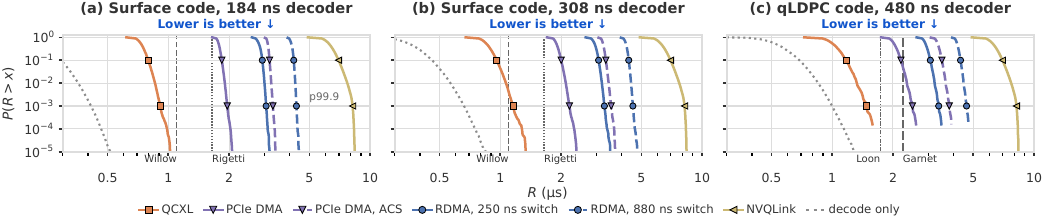}
    \caption{\capsec{Reaction-time distribution (\S\ref{sec:eval-reaction})}{Share of decisions slower than $x$ on the base machine, loaded at Willow's round; vertical lines mark each machine's round. (a, b)~Surface code with Helios ($184$\,ns median) and a $308$\,ns decoder, on Google Willow and Rigetti Ankaa-2. (c)~Gross-code machine ($3$ blocks, $15$ controllers) with a Relay-BP-class decoder ($480$\,ns), on IBM Loon and IQM Garnet; NVQLink with its GPU decoder as in (a).}}
    \label{fig:eval-ccdf}
\end{figure*}

\myparagraph{SimObjects}
Each role is a SimObject derived from one endpoint base class, which issues the role's records as $64$-B stores through a Ruby sequencer port and times their \texttt{Cmp} receipts.
On top of it, each role implements the mechanisms of \S\ref{sec:design} it owns: the controller the branch barrier (Algorithm~\ref{alg:round}), the decoder the landing banks, the deadline latch, and the direct decision push, and the root the epoch switch.
A separate round-clock SimObject models the trigger tree: it ticks all endpoints and returns the go/no-go vote after a fixed delay, outside the fabric.
Stores carry the full record, so readers check tag and epoch as in \S\ref{sec:design-additions}; decoders model decoding by its measured latency (\S\ref{sec:eval-methodology}).

\myparagraph{Ruby endpoint}
One SLICC state machine is each role's \texttt{CXL.mem} endpoint and its only path to the fabric.
It turns each store into a \texttt{MemWr} and answers each \texttt{MemWr} it receives with a \texttt{Cmp}, each on its own message class.
It sends each message to the endpoint that owns the address, as the edge port of a PBR switch routes by address.
A received record lands in the endpoint's landing banks, on-chip SRAM built from gem5 \texttt{SimpleMemory} banks behind the machine's memory port, and the \texttt{Cmp} leaves once the bank has committed the line.

\myparagraph{Garnet}
Garnet models on-chip networks, so we change its network interface, link, and router to behave as a CXL port, link, and switch.
Each \texttt{CXL.mem} message class travels on its own virtual network, and each virtual channel stands for one link credit of its class, with enough credits per class to cover the credit round trip at the lane rate.
The link carries CXL~3.1 $256$-B flits: it charges each message the $16$-B flit slots it occupies on the wire, so writes and \texttt{Cmp}s pack into flits as on a CXL link.
The PBR switch is a Garnet router, and leaf and spine switches reuse the same model; it reads only each message's destination port and holds no QEC state, so a standard CXL~3.1 switch fills its role.
The switch's traversal latency sits partly in the router pipeline and partly on its input links.
The network interface and the router serve the message classes in turn and each class oldest first, as a CXL port with one queue per class, and the router moves each message whole.
The records of one controller thus land in the order they were sent, and no class starves another.

\section{Evaluation}
\label{sec:evaluation}

\begin{figure*}[t]
    \centering
    \includegraphics[width=\textwidth]{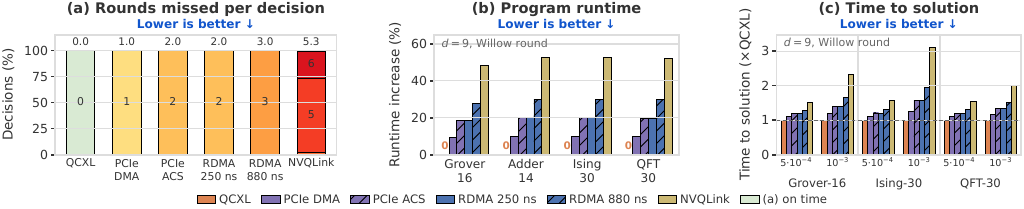}
    \caption{\capsec{From reaction time to QEC cost (\S\ref{sec:eval-reaction})}{The base machine of Figure~\ref{fig:eval-ccdf}a. (a)~Rounds each decision misses at its feed-forward point (labels), with the mean on top. (b)~Runtime added by the missed rounds. (c)~Time to one correct run relative to \projecttitle{}, at two physical error rates.}}
    \label{fig:eval-cost}
\end{figure*}

\subsection{Experimental Methodology}
\label{sec:eval-methodology}

\begin{table}[t]
  \centering
  \caption{\capsec{Simulated system parameters (\S\ref{sec:eval-methodology})}{}
}
  \label{tab:impl}
  \footnotesize
  \setlength{\tabcolsep}{4pt}
  \begin{tabular}{@{}ll@{}}
  \toprule
  \multicolumn{2}{@{}l}{\textbf{Topology by experiment}} \\
  Reaction, cost, rebinding & leaf--spine, $3$ leaves + $1$ spine \\
  Machine size & leaf-spine: $1$ switch to $26$ ctrl, then $2$--$13$ leaves of ${\leq}\,32$ \\
  & one switch: to $48$ ctrl at x4, $86$ at x2 \\
  Fan-in & $1$ switch ($\leq 16$ ctrl), then $2$--$9$ leaves ($\leq 60$ ctrl) \\
  Stragglers & $1$ switch, $13$ ctrl, $1$ decoder \\
  qLDPC & $1$ switch, $15$ or $30$ ctrl, $3$ or $6$ decoders \\
  \midrule
  \multicolumn{2}{@{}l}{\textbf{Fabric}} \\
  Links & ctrl x4 $32$\,GB/s, dec x8 $64$\,GB/s, uplink x16, $5$\,ns \\
  Flits & $256$\,B, $16$-B slots, $80$-B write \\
  Flow control & $48$ credits per class, $36$ writes in flight \\
  Switch & $80$\,ns (router $4$ + link $76$), $256$ lanes \\
  \midrule
  \multicolumn{2}{@{}l}{\textbf{Endpoints and decoders}} \\
  Endpoint & issue $43$\,ns, commit $50$\,ns \\
  Landing memory & $4$ SRAM banks, $16$\,GB/s, $8$\,ns \\
  Decoder & Helios, lognormal, $184$\,ns median, $\leq 500$\,ns \\
  Deadline latch & $350$\,ns, $2$ round banks \\
  \bottomrule
  \end{tabular}
\end{table}

\myparagraph{Model}
In the gem5 model of \S\ref{sec:implementation} (Table~\ref{tab:impl}), a $64$-B store, an $80$-B write in a $256$-B CXL~3.1 flit, commits $190$\,ns after issue without contention and $207$\,ns at the median under load; the SYN and the DEC thus take $0.38$\,\textmu s of the $0.65$--$1.2$\,\textmu s left for transport (\S\ref{sec:req-latency}). CXL hardware for this loop is not yet available: the first FPGAs with CXL~3.1 hard IP publish no latency~\cite{amd2024versalgen2}, and today's FPGA CXL devices implement CXL~1.1/2.0, without direct peer-to-peer \texttt{CXL.mem}~\cite{intel2023agilex7}, and are several times slower than ASIC ones~\cite{sun2023demystifying, wang2025cxltxn}. The model's endpoints are therefore ASIC-class, anchored on measured CXL ports and load/store latency~\cite{dassharma2024cxl, gholkar2026vistara}, the switch vendor's hop latency~\cite{panmnesia2026cxlswitch}, and the $40$\,ns from write to completion that the specification recommends for Type~3 devices~\cite[\S13.1]{cxl31_spec}.
Unless stated otherwise, decoders draw their decoding time from our cycle-accurate measurement of the Helios decoder~\cite{liyanage2023helios}: $184$\,ns at the median and $308$\,ns at p99 (Table~\ref{tab:req-decoders}).
State discrimination turns readout into syndrome bits $50$\,ns after the measurement pulse, and the patch vote (\S\ref{sec:design-protocol}) takes $90$\,ns.

\myparagraph{Base configuration}
Unless stated otherwise, the machine runs $30$ logical qubits of the rotated surface code at $d{=}9$ and is loaded at Google Willow's $1.1$\,\textmu s round.
It has $6$ decoders and $78$ controllers of $64$ qubits, Table~\ref{tab:mot-controllers}'s $76$ rounded up to six groups of $13$, on a leaf-spine of three leaves, each holding whole decoder groups, because $78$ x4 controllers exceed the $256$ lanes of the largest published CXL switch.

\myparagraph{Baselines}
We compare against three baselines, each calibrated on the round trips we measured (Table~\ref{tab:req-transports}).
PCIe peer-to-peer DMA runs through a switch tree with Access Control Services (ACS) off or on, RDMA sends RoCE~v2 writes from FPGA logic at $100$\,Gb/s through Ethernet switches of $250$\,ns or $880$\,ns, and NVQLink connects controllers to GPUs that decode in $2.1$\,\textmu s~\cite{nvidia2026cudaqqec}.
All transports place each decoder on its controllers' switch, except PCIe with ACS, which routes peer traffic through the root complex and keeps its decoders on the top switch.
They run \projecttitle{}'s QEC logic without the deadline latch, waiting for all syndromes with $32$-round buffers.

\myparagraph{Workloads}
Four programs on $30$ logical qubits translate the loop's cost into program terms.
They are Grover search over $16$ qubits~\cite{grover1996fast}, a $14$-bit ripple-carry adder~\cite{cuccaro2004ripple}, a $100$-step Trotter simulation of a $30$-spin Ising chain~\cite{lloyd1996universal}, and an approximate $30$-qubit QFT~\cite{coppersmith1994approximate}.
Each reduces to the feed-forward steps on its critical path, one per Toffoli or per T gate of a rotation synthesized to $10^{-6}$ with $60$ T gates~\cite{ross2016optimal, litinski2019game}.

\myparagraph{Metrics}
The metrics follow the loop from the fabric to the program.
We report the 99.9th percentile of the \emph{reaction time} $R$, from the tick of a logical measurement's last round to its decision at the patch's last controller, plus the vote; the \emph{rounds missed} at a feed-forward point, one per round $R$ overruns; their cost in \emph{runtime} and \emph{time to solution}, the runtime divided by the probability, from Stim, that no logical qubit fails; and, for the incast, the \emph{bank completion} time and the \emph{erasures} at the deadline.
The base configuration pools ten seeds of $3{,}000$ rounds after a $200$-round warm-up, $93{,}300$ decisions; a run counts only in steady state and with no dropped syndrome.

\subsection{Reaction Time and What It Costs}
\label{sec:eval-reaction}

\begin{figure*}[t]
    \centering
    \includegraphics[width=\textwidth]{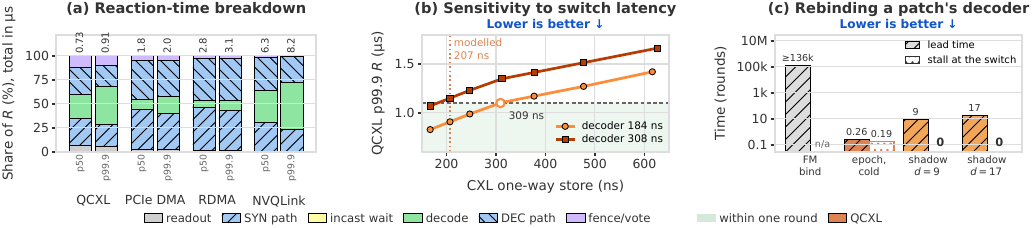}
    \caption{\capsec{Where the reaction time goes, and rebinding (\S\ref{sec:eval-reaction}, \S\ref{sec:eval-rebind})}{PCIe without ACS, RDMA with $250$\,ns switches. (a)~Stages of $R$ at p50 and p99.9. (b)~\projecttitle{}'s p99.9 against the one-way store. (c)~Rebinding lead and stall, in Willow rounds.}}
    \label{fig:eval-reaction}
\end{figure*}

\researchquestion[RQ1: Reaction time]{Does \projecttitle{} deliver decisions within one QEC round?}

\myparagraph{Reaction-time distribution}
\projecttitle{} delivers its decisions within Willow's round.
With Helios its 99.9th percentile is $0.91$\,\textmu s, and none of $93{,}300$ decisions loses a round (Figure~\ref{fig:eval-ccdf}a).
Each decision here is a patch's own logical measurement, decoded on the leaf of its controllers; \S\ref{sec:eval-rebind} adds lattice-surgery merges across leaves.
All baselines miss every machine's round at the 99.9th percentile, PCIe DMA at $2.0$--$3.3$\,\textmu s, RDMA at $3.1$--$4.3$\,\textmu s and NVQLink at $8.2$\,\textmu s.
A slower decoder shifts \projecttitle{} by its own delay.
With $308$\,ns it reaches $1.16$\,\textmu s, within Rigetti's round, and $0.4\%$ of its decisions miss Willow's (Figure~\ref{fig:eval-ccdf}b).
qLDPC codes pair slower decoders with longer rounds.
On a gross-code machine of three blocks, each $12$ logical qubits on five controllers and decoded whole by one $480$\,ns decoder, \projecttitle{} reaches $1.48$\,\textmu s, within the rounds of IBM Loon ($1.73$\,\textmu s) and IQM Garnet ($2.24$\,\textmu s) (Figure~\ref{fig:eval-ccdf}c), where PCIe DMA misses $5\%$ of the decisions on Garnet and all of them on Loon, and RDMA all of them.
Six blocks give the same $1.48$\,\textmu s, and the surface-code machine with the same decoder $1.49$\,\textmu s, so the code changes the fabric's cost by less than $10$\,ns.

\myparagraph{Where the time goes}
Transport dominates the median of $R$, while decoding causes its tail (Figure~\ref{fig:eval-reaction}a).
\projecttitle{} carries the syndromes to the decoder in $207$\,ns and the decision back in $204$\,ns; PCIe DMA takes $0.7$\,\textmu s each way, RDMA $1.25$\,\textmu s and NVQLink $1.9$ and $2.2$\,\textmu s.
From the median to the 99.9th percentile only decoding grows, from $184$ to $361$\,ns for \projecttitle{}, and each decoder latches as its last syndrome lands.

\myparagraph{Latency budget}
\projecttitle{}'s margin under the round leaves room for a slower fabric or decoder (Figure~\ref{fig:eval-reaction}b).
With Helios, the 99.9th percentile stays within Willow's round for one-way stores of up to $309$\,ns, $1.5\times$ the modelled $207$\,ns; a switch would need a hop of $182$\,ns to reach it, against the double-digit nanoseconds that shipping CXL switches report~\cite{panmnesia2026cxlswitch}.
An FPGA endpoint thus closes the loop within the round if it adds at most about $100$\,ns per store to the ASIC-class endpoints modelled here.
With the modelled fabric, the round leaves a decoding budget of $280$\,ns at the median and $470$\,ns at p99, $1.5\times$ Helios.
The two budgets trade one for one, because each nanosecond a faster fabric takes off the one-way store adds a nanosecond to the decoder's median.
A $308$\,ns decoder therefore fits once the hop drops below $55$\,ns.

\result{1}[Sub-round reaction time]{\projecttitle{} decides within the round at p99.9 ($0.91$\,\textmu s), $2.1$--$9.0\times$ faster than the baselines.}

\researchquestion[RQ2: Program cost]{What does each transport cost in runtime and qubits?}

\begin{figure*}[t]
    \centering
    \includegraphics[width=\textwidth]{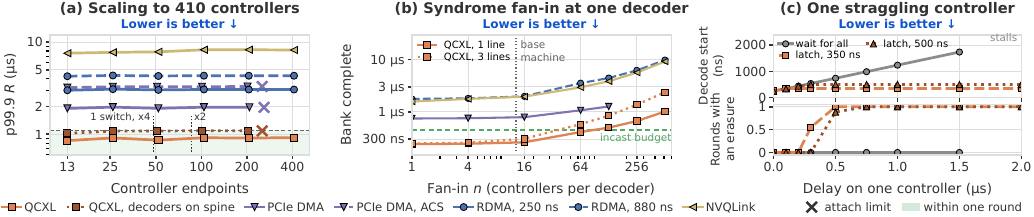}
    \caption{\capsec{Scale and incast (\S\ref{sec:eval-scale})}{(a)~p99.9 of $R$ against controllers; one switch ends at its $256$ lanes, PCIe at its bus numbers. (b)~Bank completion against fan-in, $1$ or $3$ lines per controller. (c)~One controller late by up to $2$\,\textmu s.}}
    \label{fig:eval-scale}
\end{figure*}

\myparagraph{Rounds missed}
A transport that misses the feed-forward point costs its patch whole rounds, and each transport misses an almost fixed number of them (Figure~\ref{fig:eval-cost}a).
\projecttitle{} misses none, PCIe DMA one at each decision, RDMA two or three depending on the switch, and NVQLink five or six.
The count follows from the reaction time, $\lceil R/t_r \rceil - 1$ rounds, so a transport's tail matters little once its median exceeds the round.
Switches and load add up to two missed rounds beyond what the unloaded round trips of Figure~\ref{fig:intro-late} predict.

\myparagraph{Logical runtime}
Each round missed at a feed-forward point stretches the program's critical path (Figure~\ref{fig:eval-cost}b).
\projecttitle{} adds no runtime, PCIe DMA $9$--$10\%$, RDMA $19$--$30\%$ and NVQLink $49$--$53\%$.

\myparagraph{Physical qubits}
A late loop also costs qubits, because a slower logical clock exposes all patches to more errors.
To hold the program's failure probability with Willow's $\Lambda{=}2.14$, the code needs the smallest $d'$ with $\Lambda^{(d'-d)/2} \geq (d'+1+m)/(d+1)$ for $m$ missed rounds~\cite{google2025below}.
All baselines need $d'{=}11$ instead of $9$, $1.5\times$ the qubits.
On the logical clock the baselines run $1.10$--$1.52\times$ slower, as Figure~\ref{fig:intro-late} predicts.

\myparagraph{Time to solution}
A late loop costs a program twice: it runs longer, and all patches spend that extra time exposed to errors, so it also fails more often (Figure~\ref{fig:eval-cost}c).
In Stim a $d{=}9$ patch fails with $8.4\times10^{-9}$ per round at $p{=}5\times10^{-4}$ and $2.5\times10^{-7}$ at $10^{-3}$; dividing each run's length by its success probability gives the expected time to one correct answer.
At $5\times10^{-4}$, where runs rarely fail, the baselines need $1.1$--$1.6\times$ \projecttitle{}'s time.
At $10^{-3}$ the costs multiply: the Ising simulation succeeds in $26\%$ of runs on \projecttitle{} and in $13\%$ on NVQLink, so NVQLink needs $3.1\times$ as long to reach a correct result ($2.3\times$ for Grover-16 and $2.0\times$ for the QFT), and PCIe DMA needs $1.2$--$1.3\times$.

\myparagraph{Which programs pay}
The cost follows the share of the critical path that waits for a decision, $92$--$100\%$ for all four workloads.
The Ising simulation chains $18{,}000$ synthesized T gates, Grover-16 $11{,}256$ Toffolis, the QFT $6{,}840$ T gates and the adder $28$ Toffolis, so the absolute delay grows with the chain while the relative cost stays the same.
A Clifford-only program has no feed-forward points and pays nothing.

\myparagraph{Larger codes}
A larger code amortizes each lost round over a longer logical operation.
At $d{=}17$, with $10$ logical qubits on $91$--$93$ controllers, each transport keeps its reaction time from $d{=}9$, so the baselines' clock overhead falls to $1.06$--$1.29\times$ and their qubit overhead to $1.25\times$ ($d'{=}19$).
\projecttitle{} stays within the round with Helios ($0.90$\,\textmu s) and loses $0.02$ rounds per decision with a decoder slowed by $17/9$.

\result{2}[No program slowdown]{\projecttitle{} adds no runtime; the baselines add $9$--$53\%$ and $50\%$ more physical qubits.}

\subsection{Decoder Rebinding Cost}
\label{sec:eval-rebind}

\researchquestion[RQ3: Surgery pace]{Can decoders be rebound at surgery pace without a stall?}

\myparagraph{Rebind time}
An epoch switch rebinds a decoder well within the round, and a shadow window removes its stall entirely (Figure~\ref{fig:eval-reaction}c).
The root's configuration records reach all endpoints $282$\,ns after it issues them, so a switch must be decided a quarter of a round ahead.
A cold switch then stalls the new decoder for $208$\,ns at the switch round while it loads the patch's history from the fabric-attached memory.
A shadow window streams the patch's syndromes to both decoders for the $d$ rounds before the switch, a lead the compiled surgery schedule provides, and the new decoder takes over with no stall.
The fabric manager's hot-plug, at least $100$\,ms (\S\ref{sec:bg-cxl}), remains for provisioning the machine between programs.

\myparagraph{Around a merge}
A merge is where rebinding meets the round, because two patches decode jointly for $d$ rounds and one of them therefore moves to the other's decoder.
Across leaves the merged measurement takes $1.17$\,\textmu s with a shadow window, $0.3$\,\textmu s above the $0.9$\,\textmu s steady state, since the decision now crosses the spine; fusion, which exchanges boundary records across the spine every round, takes $1.29$\,\textmu s.
Within one leaf a merge loses no round with a shadow window or a cold switch, so a compiler that places patches that merge on the same leaf keeps all decisions within the round.

\myparagraph{Merges at scale}
Placement sets what lattice surgery costs as the machine grows.
On the machines of Figure~\ref{fig:eval-scale}a, up to $410$ controllers, we merge $10\%$ or $40\%$ of the patches in pairs every logical operation, each with a shadow window.
When the merging patches' decoders share a leaf, all decisions stay within the round, at most $0.94$\,\textmu s at the 99.9th percentile, with no record erased.
Random pairing sends $59$--$96\%$ of the merges across leaves, and the moved patch's syndromes then arrive after the $350$\,ns deadline and are erased; a deadline extended for the two extra switches, $520$\,ns, keeps them at the cost of one round in $13$--$22\%$ of the merged decisions.
Configuration records grow with the merge rate: at $410$ controllers and $40\%$, the root issues $213$ per logical operation and needs a four-round lead instead of two.

\result{3}[Sub-round rebinding]{An epoch switch rebinds a decoder in a quarter round; a shadow window hides the stall.}

\subsection{Scale and Incast}
\label{sec:eval-scale}

\researchquestion[RQ4: Scalability]{Does the loop stay within one round as the machine grows?}

\myparagraph{Machine size}
\projecttitle{} holds its reaction time from $13$ to $410$ controllers, which drive $5$ to $160$ logical qubits at $d{=}9$, from $805$ to $25{,}760$ physical qubits (Figure~\ref{fig:eval-scale}a).
On the leaf-spine its 99.9th percentile stays at $0.85$--$0.92$\,\textmu s with no decision late, and on one switch at $0.85$--$0.95$\,\textmu s until the switch runs out of lanes.
Locality sets the margin.
With all decoders on the spine, each syndrome crosses two switches and the 99.9th percentile reaches the round ($1.02$--$1.10$\,\textmu s), and this placement fits the spine's $256$ lanes only up to $202$ controllers.
The baselines are flat too, each above the round, and PCIe stops at $208$ controllers, where its tree runs out of bus numbers.

\result{4}[Size-independent reaction time]{From $13$ to $410$ controllers, \projecttitle{}'s p99.9 stays at $0.85$--$0.92$\,\textmu s.}

\researchquestion[RQ5: Incast]{Does every round's syndrome incast close on time?}

\myparagraph{Fan-in}
\projecttitle{} completes a decoder's bank in a few hundred nanoseconds at the fan-in of a patch window (Figure~\ref{fig:eval-scale}b).
One line from each of $n$ controllers completes in $240$\,ns for one controller and $665$\,ns for $256$ on an x8 link, and in $580$\,ns on an x16 link; the bank stays within the $0.45$\,\textmu s that Willow's round leaves for the incast after readout, decoding at p99, the return store, and the vote up to $64$ controllers.
The baselines take $3.0$--$7.6\times$ as long at the $16$ controllers of a window and at least $2.5\times$ at any fan-in.
PCIe DMA needs $0.7$--$1.3$\,\textmu s up to $128$ controllers, the last point of the sweep within the $208$ controllers its bus numbers allow, and RDMA and NVQLink need $1.6$--$9.8$\,\textmu s up to $512$.
Decisions flow back at a far lower rate: Grover-16 sends $0.8$ decision lines per round against one syndrome line per controller, so the return plane carries $10$--$100\times$ less traffic.

\myparagraph{Stragglers}
The deadline latch keeps one late controller from delaying its patch (Figure~\ref{fig:eval-scale}c).
We delay one controller of a $13$-controller patch by up to $2$\,\textmu s every round.
Waiting for all records passes the delay on: each decision loses a round from $500$\,ns, and the patch stalls at $2$\,\textmu s.
Latching at $350$\,ns caps $R$ at $1.01$\,\textmu s at any delay with no decision late, and turns the late controller's records into erasures; a $500$\,ns deadline leaves $2\%$ of the decisions late at Willow's round.
The code absorbs these erasures.
In Stim, erasing up to $3\%$ of controller-rounds costs at most $5\%$ of $\Lambda$; erasing $10\%$ keeps $80$--$86\%$.

\result{5}[On-time incast]{\projecttitle{} closes a $16$-controller incast in $260$\,ns and caps $R$ at $1.01$\,\textmu s under a straggler.}

\section{Related Work}
\label{sec:related}

\myparagraph{Real-time QEC decoding}
Decoding at the round rate is an active area spanning algorithms~\cite{pymatching_higgott_2025, delfosse2021unionfind, bausch2024alphaqubit}, decoder architectures on FPGAs, ASICs, and superconducting logic~\cite{das2022afs, holmes2020nisqplus, ueno2021qecool, vittal2023astrea, alavisamani2024promatch, liyanage2023helios, wu2025microblossom, barber2025realtime, bascones2026gari, yang2026nndecoder}, predecoders that shrink syndrome bandwidth~\cite{delfosse2020hierarchical, smith2023predecoder, knapen2025pinball}, window-parallel decoding~\cite{skoric2023parallel, tan2023parallel, bombin2023modular, wu2023fusion}, benchmarks~\cite{Maurya2025decoderbench}, and hardware demonstrations~\cite{google2025below, caune2024demonstrating, sundaresan2023matching}; timing analyses and surveys frame the loop these decoders sit in~\cite{fowler2012timing, decoding_2023, tang2026hierarchical}.
\projecttitle{} complements all of them: it brings syndromes to any decoder and its decisions back to all controllers within the round, and it gives window-parallel decoding a fabric on which any decoder can take any window.

\myparagraph{Control stacks and quantum-classical links}
FPGA control systems run feedback within one controller or a hard-wired cluster~\cite{xu2021qubic, fruitwala2023qubic2, fruitwala2024distributed, stefanazzi2022qick, yang2022FPGA, messaoudi2020a, wuwei2025artery, multifpga2025aurora}, control microarchitectures, simulators, and cryogenic electronics scale control toward thousands of qubits~\cite{tannu2017taming, fu2019eqasm, byun2022xqsim, min2023qisim, tian2025youtiao, staszewski2021cryo, intel2021horseridge}, and synchronization schemes align patches across the machine~\cite{Maurya_2025}.
NVQLink couples controllers to GPU decoders over RoCE~\cite{nvidia2025nvqlink, caldwell2025nvqlink, nvidia2026cudaqqec, nvidia2026cudaqrealtime}, THQLink and Backline couple them to CPUs~\cite{lao2026thqlink, lee2026backline}, and DECONET networks FPGA decoders for lattice surgery~\cite{liyanage2025deconet}; modular architectures link QPUs over quantum channels~\cite{ang2024arquin, alarcon2023scalable, lin2024codesign, caleffi2024distributed}.
\projecttitle{} adds QEC's delivery semantics, deadlines, and multicast to a routed load/store fabric.

\myparagraph{CXL systems}
CXL research targets memory: pooling and tiering~\cite{li2023pond, maruf2023tpp, gouk2022directcxl}, shared memory across hosts~\cite{zhang2023cxlshm}, characterization and deployment~\cite{sun2023demystifying, gholkar2026vistara}, fabric simulation~\cite{an2026xerxes}, and switch and controller silicon~\cite{panmnesia2026cxlswitch, panmnesia2024cxlgpu}, alongside proprietary coherent links~\cite{nvidia2022c2c, nvidia2025nvlinkfusion}.
\projecttitle{} turns CXL into a hard real-time control plane of posted stores.

\myparagraph{Coherence and low-latency transports}
Heterogeneous coherence work synthesizes, bridges, and verifies protocols across devices~\cite{oswald2018protogen, oswald2020hieragen, oswald2022heterogen, olson2017crossingguard, alsop2018spandex, goens2023compound, lefort2026c3, lefort2026vcxlgen}, and DeNovo shows that data with a known single writer can drop invalidations~\cite{choi2011denovo}.
Datacenter RDMA and RPC systems~\cite{dragojevic2014farm, kalia2014herd, kalia2019erpc} and FPGA network stacks~\cite{korolija2020coyote, sidler2020strom} bring network round trips to microseconds over PCIe~\cite{neugebauer2018pcie}, and time-triggered architectures bound the tail by scheduling every message on a global clock~\cite{kopetz2003tta}.
\projecttitle{} joins both ideas for QEC: single-writer line records checked on schedule keep coherence off the real-time path.

\section{Lessons Learned}
\label{sec:lessons}
\label{sec:conclusion}

Several results hold for any QEC control plane and fabric.

\begin{itemize}[leftmargin=*, labelindent=0pt]
    \item \textbf{The round is the only threshold that counts.}
    A late decision costs whole rounds, and any loss, from one round to five, forces $d{=}11$ instead of $9$ on Willow, $1.5\times$ the qubits.
    A faster loop therefore pays off only once it fits within the round at p99.9.
    \item \textbf{Decoding and transport share one budget.}
    A $2.1$\,\textmu s GPU decode misses two Willow rounds even over a zero-latency link, so GPUs fit throughput-bound decoding, while FPGA or ASIC decoders serve the real-time path.
    \item \textbf{The protocol stack sets the transport cost.}
    On the same FPGAs and cable, a RoCE stack takes $13\times$ a raw serial link's $0.40$\,\textmu s, and the fastest NIC we measured needs $3.4\times$ the transport budget.
    \item \textbf{Placement decides whether the fabric scales.}
    Each extra switch adds $85$\,ns, and merges across switches cost a round in $13$--$22\%$ of their decisions, so placement belongs to the design.
    \item \textbf{Bound the incast and let the code absorb the rest.}
    A deadline latch turns a straggler's delay into erasures, and erasing $3\%$ of the controller-rounds lowers $\Lambda$ by at most $5\%$.
    \item \textbf{Rebinding belongs in the data plane.}
    Pre-loaded tables switched by an in-band record rebind a decoder in a quarter round.
\end{itemize}

\projecttitle{} applies these lessons to CXL~3.1 and delivers every decision within the round, $2.1$--$9.0\times$ faster than today's transports.

\begin{acks}
We thank Theofilos Augoustis for support with our FPGA-based decoding measurements and Aleksandra Świerkowska for feedback on this work.
We used AI assistants to help with writing and code generation; the authors reviewed all output and take full responsibility for this paper.
This work was supported in part by the DFG Priority Programs ``Disruptive Memory Technologies'' (SPP~2377) and ``Resilience in Connected Worlds -- Mastering Failures, Overload, Attacks, and the Unexpected (Resilient Worlds)'' (SPP~2378), and by the Bavarian State Ministry of Science and the Arts as part of the Munich Quantum Valley (MQV), grant number 6090181.
\end{acks}

\bibliographystyle{IEEEtranS}
\bibliography{bibliography}

\end{document}